\documentclass[sigconf,screen]{acmart}
\AtBeginDocument{%
  }

\copyrightyear{2027}
\acmYear{2027}
\setcopyright{cc}
\setcctype{by}
\acmConference[CHI '27]{Proceedings of the 2027 CHI Conference on Human Factors in Computing Systems}{May 10--14, 2027}{Pittsburgh, PA, USA}
\acmBooktitle{Proceedings of the 2027 CHI Conference on Human Factors in Computing Systems (CHI '27), May 10--14, 2027, Pittsburgh, PA, USA}
\acmDOI{10.1145/3856830.3876002}
\acmISBN{979-8-4007-3071-9/2027/05}

\begin{document}
\title{ScentRemix: Exploring Natural-Language Olfactory Editing of Existing Scents}

\author{Chih-Hung Lee}
\authornote{Equal contribution}
\orcid{0009-0007-5949-389X}
\affiliation{%
  \institution{Tsinghua University}
  \city{Beijing}
  \country{China}}
\email{lizhihon23@mails.tsinghua.edu.cn}

\author{Yu Zhang}
\authornotemark[1]
\orcid{0009-0005-6226-0742}
\affiliation{%
  \institution{Tsinghua University}
  \city{Beijing}
  \country{China}}
\email{yu-zhang21@mails.tsinghua.edu.cn}

\author{Hewen Zhang}
\orcid{0009-0003-8588-5281}
\affiliation{%
  \institution{Tsinghua University}
  \city{Beijing}
  \country{China}}

\author{Qihan Zhao}
\orcid{0009-0009-6811-5959}
\affiliation{%
  \institution{Tsinghua University}
  \city{Beijing}
  \country{China}}

\author{Xiaowan Xu}
\orcid{0009-0001-1526-2690}
\affiliation{%
  \institution{Tsinghua University}
  \city{Beijing}
  \country{China}}

\author{Gang Yu}
\orcid{0009-0009-0993-8410}
\affiliation{%
  \institution{Tsinghua University}
  \city{Beijing}
  \country{China}}

\author{Rui Zhang}
\orcid{0009-0007-1953-0844}
\affiliation{%
  \institution{Tsinghua University}
  \city{Beijing}
  \country{China}}

\author{Rong Shi}
\orcid{0009-0002-8874-5463}
\affiliation{%
  \institution{Tsinghua University}
  \city{Beijing}
  \country{China}}

\author{Qi Lu}
\authornote{Corresponding author}
\orcid{0000-0003-4507-1382}
\affiliation{%
  \institution{Tsinghua University}
  \city{Beijing}
  \country{China}}
\email{luq@mail.tsinghua.edu.cn}

\author{Yingqing Xu}
\orcid{0009-0003-6304-4262}
\affiliation{%
  \institution{Tsinghua University}
  \city{Beijing}
  \country{China}}

\begin{abstract}
Existing olfactory interfaces support selecting, combining, and generating scents, yet editing existing scents remains less explored. We present ScentRemix, an AI-assisted system for iterative, language-guided scent editing that keeps a scent base as a perceptual reference while adding adjustable scent materials. 6 modifiers were refined through consultation with 7 experts. A mixed-methods study with 45 participants examined captured and commercial scent bases across apple, banana, and pineapple using questionnaires, round-level ratings, and semi-structured interviews. Participants formed intentions relative to scent bases and refined requests through smelling successive versions. They distinguished request fulfillment from personal liking and whether retained characteristics were desirable. Participants identified unmet expectations while remaining uncertain about their causes. We propose version relationship as a lens for interpreting edited scents as revisions of their bases. These findings position scent editing as complementary to generation and inform future interfaces supporting modification, comparison, and reuse in everyday and creative activities.
\end{abstract}



\begin{teaserfigure}
    \centering
    \includegraphics[width=0.875\textwidth]{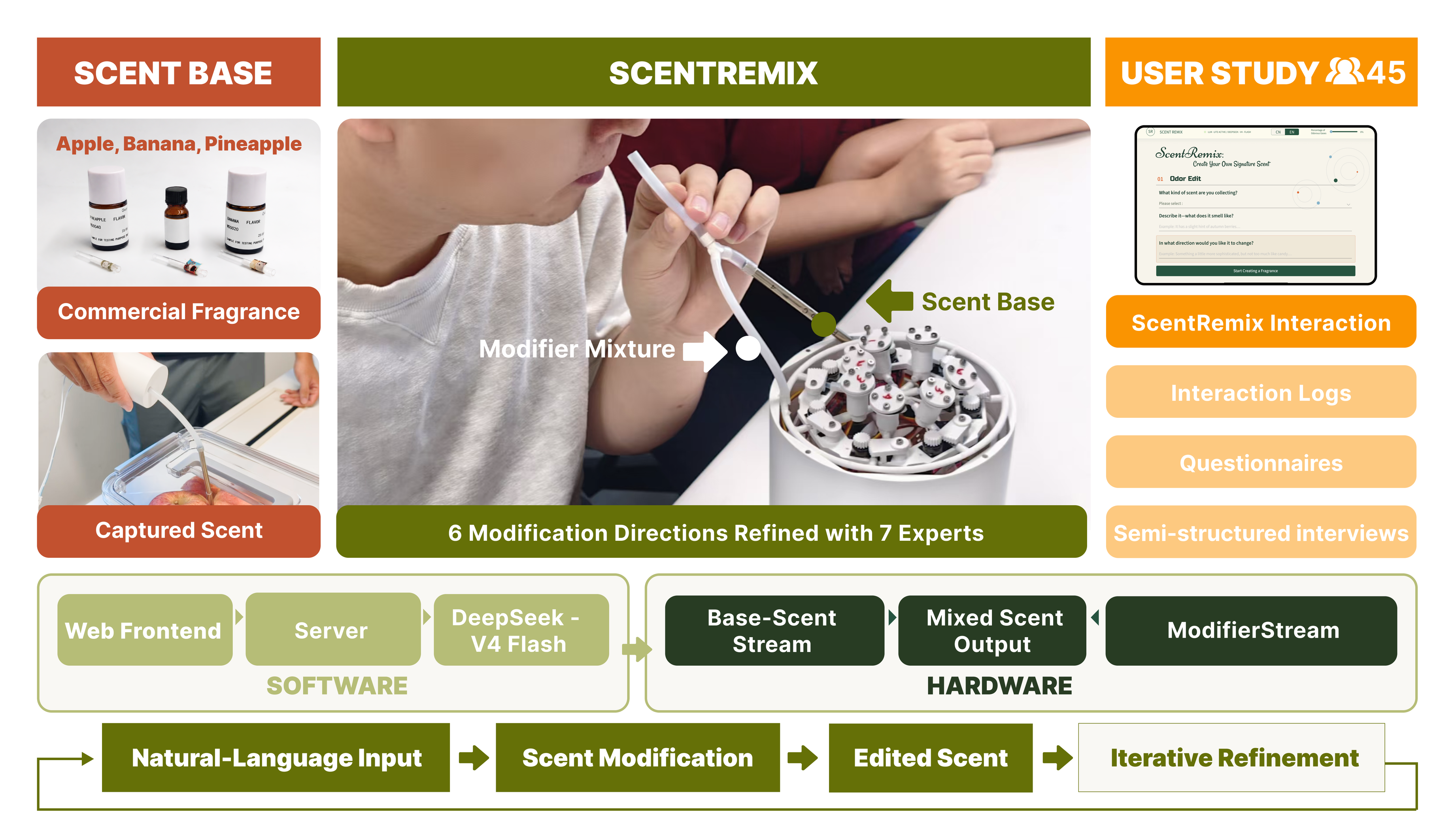}
    \caption{\textbf{Overview of olfactory editing with ScentRemix.}
    Captured scents and commercial fragrances serve as editable bases. Natural-language intentions are mapped to 6 expert-refined modifiers and realized through multi-channel scent delivery. A 45-participant study examined iterative smelling and feedback through logs, questionnaires, and interviews.}
    \Description{Overview of ScentRemix organized into scent bases, system implementation, and user study. The left shows commercial apple, banana, and pineapple fragrances and fruit-scent capture. The center shows a person smelling the combined output of a scent-base stream and a modifier-mixture stream, with six modification directions refined through consultation with seven experts. The right shows the interface and summarizes a study with 45 participants using interaction logs, questionnaires, and semi-structured interviews. Along the bottom, software and hardware diagrams connect natural-language input to scent modification, edited scent delivery, and iterative refinement.}
    \label{scentremix_overview}
    \bigskip
\end{teaserfigure}

\maketitle

\section{Introduction}

Olfaction is becoming an increasingly important sensory medium in human-computer interaction (HCI). Prior work has explored the role of scent in virtual reality \cite{li2025mid, zhang2026berno}, supporting emotion and memory \cite{amores2023olfactory, lee2026playscent}, delivering notifications \cite{maggioni2020smell, noh2026robot}, and enriching multisensory narratives \cite{zhang2024odoragent, yu2026paint}. Beyond presenting predefined scents, HCI research has also begun to support users in actively selecting, combining, and creating olfactory experiences, positioning scent as a medium that users can participate in and shape. These systems typically rely on predefined fragrances, essential oils, or constrained scent libraries, from which users select and combine materials to produce different olfactory outcomes \cite{maggioni2019owidgets, brooks2023smell, fu2024aromablendz, fei2025odorcarousel}.

More recently, AI-assisted scent generation systems have enabled scent creation through natural-language and multimodal inputs, reducing the need for direct material selection and blending \cite{wen2026aromagen, clarke2026anemoia}. These systems expand possibilities for scent creation and iterative refinement, but typically begin by generating a target scent from semantic input. Meanwhile, modifying existing scents is already an established practice in professional perfumery, where formulations are refined through descriptive feedback and sensory evaluation \cite{Yokoi2026}. However, less attention has been paid in HCI to how people interactively edit a scent that already exists. Like editing a photograph after it has been taken, or remixing music from existing material, scent editing begins with something already perceptible and asks what should change, what should remain, and how the result relates to what came before. This shifts attention from specifying a target scent alone to exploring change and continuity across successive versions of an existing scent.

To investigate this form of interaction, we present ScentRemix, an AI-assisted system for language-guided editing of existing scents, instantiated here with fruit scents. We use scent editing to describe the selective transformation of an existing scent relative to its perceived qualities. ScentRemix adopts an additive implementation in which the original scent base remains physically present across edited versions, while 6 expert-refined modifiers introduce adjustable changes. Rather than requiring users to select and tune these modifier channels directly, the interface allows them to express desired perceptual changes in natural language, including abstract and experiential descriptions. An LLM interprets these intentions within the available controls. Users then smell, evaluate, and refine successive versions. This approach allows us to investigate how users articulate and revise editing intentions, while the available modifiers and persistent scent base constrain which changes can be realized. We refer to the existing scent being modified as the scent base.

This framing also broadens what can serve as a scent base. Recent work on scent capture, preservation, and replay has expanded the possible sources of olfactory materials, enabling scents encountered in the physical world to be captured and reused in subsequent interactions \cite{lu2020exploring, lee2026scentecho}. Accordingly, we consider 2 types of existing scent bases in ScentRemix: captured scents and commercial fragrances, allowing us to examine how different scent sources shape the editing process and its outcomes.

We use fruit scents as a concrete domain for studying scent editing. Fruits are familiar everyday odor objects for which non-expert users can relatively easily form perceptual references and describe scent characteristics. Their odors also exhibit perceptible changes across ripeness, fruit parts, and postharvest conditions \cite{el2013advances, xiao2023characterization}, and fruit scents have been used in prior olfactory interaction and scent-generation research \cite{metatla2019like, wen2026aromagen}. Fruit therefore provides a suitable domain in which to investigate editing based on an existing scent.

We investigate 3 research questions about how users engage with scent editing and envision its use:

\begin{enumerate}
    \item[\textbf{RQ1}] How do non-expert users form, express, and refine editing intentions, and how do different scent bases shape this process?

    \item[\textbf{RQ2}] How do users perceive and evaluate edited scents, and where do results fall short of their expectations?

    \item[\textbf{RQ3}] How do users envision incorporating scent editing into everyday and creative activities?
\end{enumerate}

Figure~\ref{scentremix_overview} provides an overview of the scent bases, the ScentRemix editing workflow, and the user study conducted in this work.

We evaluated ScentRemix in a mixed-methods study with 45 participants. Each participant worked with 1 of 3 fruits---apple, banana, or pineapple---and edited both a researcher-prepared captured scent and a commercial fragrance through iterative natural-language interaction. We combined questionnaire responses, round-level similarity ratings from interaction logs, and semi-structured interviews to examine editing outcomes, iterative experiences, and participants' interpretations. The findings show how scent bases shaped what participants wanted to change and how smelling successive versions helped them refine their requests. Participants distinguished whether requests were fulfilled from whether retained characteristics were desirable and results were personally appealing. They could also identify unmet expectations while remaining uncertain about their causes. Participants also envisioned using scent editing with existing products, encountered scents, and remembered experiences across everyday and creative activities.

Our work makes 3 main contributions:

\begin{itemize}

    \item \textbf{A conceptual framing of olfactory editing as relational transformation.}
    We examine how users selectively change an existing scent while considering which characteristics should remain. We propose \emph{version relationship} as a lens for understanding how users perceive edited scents as revisions of their bases, distinguishing perceived continuity from whether retained characteristics are actually desired.

    \item \textbf{The design and implementation of ScentRemix for language-guided editing of existing scents.}
    The system combines a persistent scent base, 6 expert-refined modifiers, LLM-assisted interpretation of open-ended requests, and multi-channel scent delivery to support iterative modification. We document how perceptual meaning, material feasibility, and cross-fruit applicability informed the modifier design, providing a concrete implementation for exploring this interaction paradigm.

    \item \textbf{Empirical insights into how non-experts express, refine, and evaluate scent-editing intentions.}
    Through a 45-participant mixed-methods study, we examine how existing scent bases shape editing goals, how successive smelling experiences inform revision, and how users evaluate request fulfillment, feature retention, and personal preference. We also identify uncertainties surrounding unsuccessful edits and report participants' envisioned uses of scent editing.

\end{itemize}

\section{Related Work}

We review 3 strands of research relevant to olfactory editing: scent materials and sources, semantic representations of odor perception, and AI-assisted scent generation and refinement. Together, they motivate treating an existing scent as an editable reference, expressing desired changes semantically, and evaluating successive versions.

\subsection{Olfactory Materials and Scent Bases}

Olfactory interfaces have used pre-prepared scents, composable odor components, and scents captured from physical objects or environments. Early systems used prepared scents for notifications, multisensory interaction, and feedback \cite{bodnar2004aroma,seah2014sensabubble,amores2017essence}. inScent used replaceable cartridges for mobile notifications \cite{dobbelstein2017inscent}, while Smell \& Paste and O\&O supported rapid prototyping with commercial or everyday odor sources \cite{brooks2023smell,lei2022diy}. These systems lowered barriers to olfactory interaction, but largely centered on selecting, configuring, or orchestrating existing scents.

Other systems expand output possibilities through composition. AromaBlendz supports personalized mixtures of essential oils \cite{fu2024aromablendz}, Mul-O exposes odor channels, intensity, and temporal relationships \cite{gao2024mul}, and odor recorders approximate target odors through limited base components and mixing ratios \cite{nakamoto2016olfactory,iseki2022study}. Such approaches move beyond single-scent selection while remaining bounded by the available material set.

Physical odor capture provides another type of scent base. Analytical chemistry introduced the concept of an olfactive camera for sampling and reconstructing real-world odors \cite{chaintreau2019representativeness}. HCI later explored collecting and replaying everyday odors \cite{lu2020exploring}, while ScentEcho investigated compact adsorbent-based capture, storage, and replay \cite{lee2026scentecho}. Captured scents are not necessarily more complete or authentic than commercial scents, but provide perceptual references tied to particular physical sources.

Prior work therefore supports interaction with prepared, compositionally generated, and physically captured scents, but has rarely treated an existing scent as an \emph{editable scent base}: a reference that remains present while selected characteristics are deliberately changed. We also know relatively little about how the source of that base shapes users' editing intentions, strategies, and evaluations.

\subsection{Odor Semantics and Actionable Dimensions}

Odors can be difficult to name and describe in many Western-language contexts \cite{olofsson2015muted}, although this varies across languages and cultures \cite{majid2014odors}. People nevertheless describe olfactory experiences through sources, perceptual qualities, evaluations, and contextual associations \cite{horberg2022semantic}. Experts tend to use more specific and consistent vocabularies, while non-experts rely more on evaluative and everyday terms \cite{croijmans2016not}. Natural language is therefore not a precise odor code, but can still convey perceived characteristics and desired changes.

Cross-sensory correspondences further show that odors can be associated with shapes, textures, and emotions \cite{metatla2019like,RobertsMorgan2026}. For fruit-related scents, expressions such as ``crisp,'' ``watery,'' or ``fluid'' may draw on multisensory expectations involving smell, taste, and texture rather than isolated olfactory qualities \cite{Spence2015}. Such expressions can help users articulate editing intentions but do not necessarily correspond to independently controllable odor dimensions.

Prior work has represented odor perception through multidimensional descriptor profiles \cite{dravnieks1985atlas}, affective dimensions such as pleasantness and arousal \cite{bensafi2002autonomic}, the Geneva Emotion and Odor Scale (GEOS) \cite{chrea2009mapping}, and data-driven semantic or perceptual dimensions \cite{zarzo2009understanding,castro2013categorical}. The Principal Odor Map further demonstrates that relationships between molecular structure and perceptual descriptors can be learned computationally to some extent \cite{lee2023principal}. These representations characterize odors, but do not by themselves define actionable editing operations.

Some work connects descriptors to compositional change by optimizing limited sets of odor components and their proportions \cite{aleixandre2024automatic}, while odor-reproduction research similarly approximates targets through base odorants and mixing ratios \cite{iseki2022study,prasetyawan2024odor}. However, odor mixtures are nonlinear. Components may mask, enhance, or produce emergent percepts that alter intensity, pleasantness, and quality \cite{thomas2014perception}. Open-ended natural-language expressions therefore cannot be assumed to map directly onto reliable material operations.

Overall, prior work has separately studied odor language, perceptual structure, and descriptor-to-composition mappings. Less explored is how open-ended expressions from non-experts can be translated into interpretable and materially realizable directions for modifying an existing scent.

\subsection{Existing Scent Refinement and AI-Assisted Olfactory Interaction}

Revising scents in response to verbal descriptions and evaluations is an established practice in professional perfumery. Fragrance development commonly involves interpreting client briefs, developing candidate formulations, and iteratively refining them through sensory evaluation and feedback \cite{Yokoi2026}. Such practices rely on professional expertise to translate desired perceptual qualities into material-level decisions, often through adjustments to existing formulations. ScentRemix builds on this iterative logic but investigates an interactive setting in which users express desired changes to an existing scent without accessing or manipulating its underlying formulation. Rather than presenting scent modification itself as a new practice, we examine how it can be supported as an interactive experience in HCI.

Recent systems use language and multimodal AI to generate olfactory content from text, images, and video. OdorAgent produces scent sequences aligned with audiovisual scenes \cite{zhang2024odoragent}, Anemoia maps images and generated narratives to formulations from a predefined scent library \cite{clarke2026anemoia}, and recent video-to-scent work generates structured olfactory plans from video semantics \cite{wang2026video}. These systems demonstrate how semantic input can support scent generation and orchestration.

AromaGen more directly supports iterative creation. A multimodal language model maps free-form text or images to mixtures of 12 base odorants, after which users can smell and refine the generated scent through natural-language feedback \cite{wen2026aromagen}. Its initial scent is generated from semantic input, and subsequent refinements operate on that result.

ScentRemix instead begins with a pre-existing scent, either a commercial fragrance or one captured from a physical source, whose underlying formulation is not directly manipulated. Importantly, natural-language input and iterative refinement are not unique to ScentRemix, as AromaGen already supports both. The distinction lies in the relational nature of the editing task: users encounter a particular scent, identify what they wish to change or preserve relative to it, and evaluate successive versions against that starting point. In our additive implementation, the original scent remains physically present while modifiers are introduced, providing material continuity without guaranteeing perceptual preservation. This also constrains which changes are achievable, as discussed in Section 8.1. Thus, our focus is on how a persistent, pre-existing scent shapes editing intentions, judgments of change and retention, and relationships between versions, rather than on iteration or natural-language control alone.

Language-driven olfactory systems also raise questions about AI--human perceptual alignment. Sniff AI inferred odor identities from participants' descriptions and found uneven alignment across odors \cite{zhong2024sniff}, while Smell with Genji used AI as a co-smelling partner to support reflection on convergent and divergent interpretations \cite{chen2026smell}. These studies suggest that AI can help interpret and communicate about odors without replacing direct olfactory judgment.

Accordingly, ScentRemix uses AI as a semantic intermediary between open-ended language and executable scent adjustments. Users describe how an existing scent should change, smell the resulting version, and refine it through direct comparison. Olfactory editing is therefore an iterative negotiation among linguistic interpretation, physical modification, and perception.

\section{Developing Scent Modifiers and Preparing Scent Bases}
\label{sec:modifier_development}

\begin{figure}[H]
    \centering
    \includegraphics[width=\linewidth]{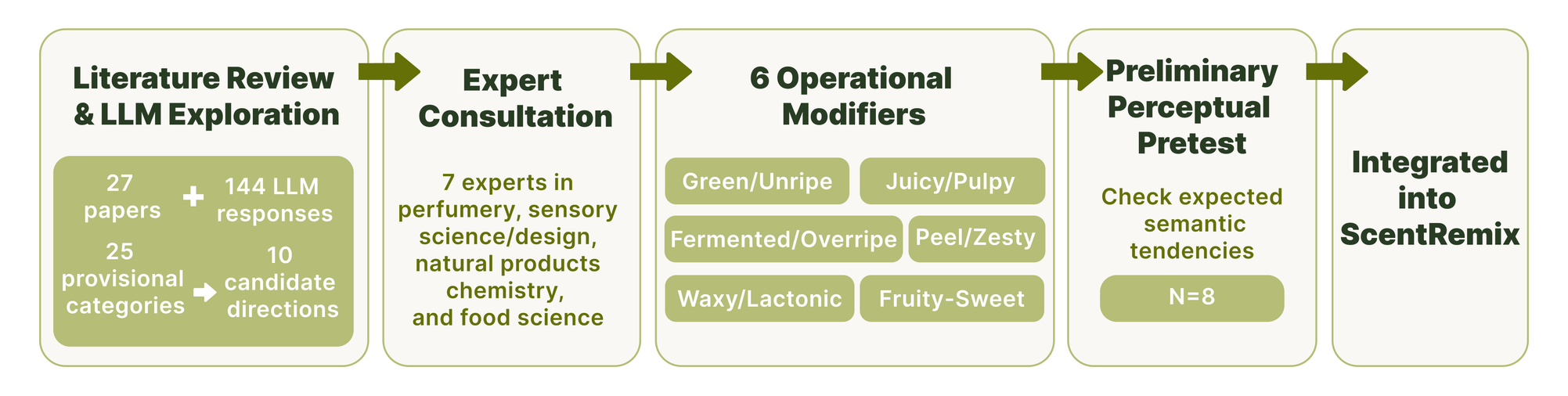}
    \caption{\textbf{Development of the scent modifier set used in ScentRemix.}
    Fruit-aroma literature and LLM-assisted exploration informed candidates, which 7 experts helped refine into 6 operational modifiers. A preliminary perceptual pretest ($N=8$) checked the prepared stimuli's expected semantic tendencies before system integration.}
    \Description{Left-to-right pipeline for developing the scent modifiers. A review of 27 papers and exploration of 144 LLM responses produced 25 provisional categories, consolidated into 10 candidate directions. Consultation with seven experts informed six operational modifiers: green/unripe, juicy/pulpy, fermented/overripe, peel/zesty, waxy/lactonic, and fruity-sweet. A preliminary perceptual pretest with eight participants checked their expected semantic tendencies before integration into ScentRemix.}
    \label{modifier_pipeline}
\end{figure}

ScentRemix requires physically realizable modification directions that remain meaningful to non-expert users. Figure~\ref{modifier_pipeline} summarizes their development through literature review, LLM-assisted exploration, expert consultation, and perceptual pretesting. This section details these steps and the preparation of captured scent and commercial fragrance bases for the study.

\subsection{From Open-Ended Descriptions to Candidate Scent Modification Directions}

Fruit odors can be described through odor qualities, ripeness, fruit parts, and storage or processing states~\cite{el2013advances, mostafa2022floral}. These descriptions span both perceptual qualities and source-related states, suggesting that a narrow set of terms defined in advance may not capture the range of characteristics relevant to scent editing. To broaden the candidate vocabulary beyond an initially researcher-defined set, we reviewed 27 studies on fruit aroma, sensory description, and olfactory perception. We identified relevant studies through targeted searches around fruit aroma, sensory descriptors, ripeness, fruit parts, and storage-related odor changes, and retained those reporting perceptual descriptors or odor characteristics potentially relevant to fruit-scent modification. The reviewed literature covered green and ripe states, peel and pulp, sweet and floral aromas, lactonic qualities, cultivar variation, and storage conditions~\cite{xiao2023characterization, zhu2019characterization}.

We treated these descriptors as exploratory cues rather than independent modification dimensions. Fruit odors arise from multiple volatile compounds and their relative proportions, making simple one-to-one mappings between perceptual descriptors and material changes unlikely~\cite{lee2026discrimination}. Green notes, for example, may indicate unripe fruit or peel-related characteristics~\cite{baietto2015electronic, xiao2023characterization}, while olfactory sweetness is not equivalent to gustatory sweetness, which also involves taste and factors such as sugar content~\cite{el2013advances}.

Building on the literature review, we used GPT-5.5 to generate 144 synthetic responses to fruit-odor modification scenarios and open-ended questions. Semantically similar expressions were manually grouped into 25 provisional categories. We then consolidated these categories by considering whether they shared the same operational goal, differed only by fruit- or context-specific examples, required an external reference, or instead functioned as constraints or clarification conditions. This resulted in 10 broader candidate transformation categories spanning direct odor edits, fruit-state changes, reference-based transformations, cross-modal impressions, preference-based goals, and identity-preserving constraints. These candidates served as discussion material for the subsequent expert consultation rather than as validated or equivalent modifier dimensions.

\subsection{Expert Consultation and the Formation of 6 Fruit Scent Modifiers}

The expert consultation aimed to connect candidate editing directions with controls that had a clear intended perceptual meaning and a plausible material basis. We conducted recorded and transcribed semi-structured interviews with 7 experts recruited through social media and professional networks (E1--E7). Their backgrounds spanned perfumery, aromatic applications, sensory design, food science, natural plant aromas, and related sciences. Table~\ref{tab:experts} summarizes their relevant backgrounds. E6 had formal professional perfumery training in the IFF--ISIPCA Scent Design and Creation program, which IFF describes as a Master's-level fragrance-creation program \cite{iff_isipca_scent_design}. Interviews were conducted online and lasted approximately 45 minutes.

\begin{table}[H]
    \centering
    \caption{\textbf{Backgrounds of the 7 experts consulted during modifier development.}
    The experts contributed complementary perspectives from perfumery, aromatic applications, sensory design, food science, and related disciplines.}
    \label{tab:experts}
    \Description{Backgrounds of the seven experts consulted during modifier development. E1 is an aromatherapy practitioner experienced in natural plant aromas, DIY perfumery, and scent-related emotion and memory. E2 is a perfumery educator and fragrance-project incubator with nearly ten years of perfumery exposure and experience teaching non-technical learners. E3 is a sensory designer and fragrance-product creator. E4 is a botany-trained aroma practitioner experienced in natural materials and fruit and plant aromas. E5 is a food-science and analytical-chemistry research and development scientist experienced in sensory evaluation and instrumental flavor analysis. E6 has formal IFF–ISIPCA perfumery training and expertise in fragrance materials and descriptor-to-material mapping. E7 is a perfumery trainee with academic training in biochemistry and neuroscience and master's-level professional perfumery training.}
    \begin{tabular}{p{0.12\columnwidth} p{0.76\columnwidth}}
        \toprule
        \textbf{Expert} & \textbf{Relevant Background} \\
        \midrule

        \textbf{E1} &
        Aromatherapy practitioner with experience in natural plant aromas, DIY perfumery, and scent-related emotion and memory. \\

        \textbf{E2} &
        Perfumery educator and fragrance-project incubator with nearly 10 years of perfumery exposure and experience training non-technical learners. \\

        \textbf{E3} &
        Sensory designer and fragrance-product creator with experience in candles, fragrance sprays, and sensory product development. \\

        \textbf{E4} &
        Botany-trained aroma practitioner with experience in natural materials, fruit and plant aromas, and naturalistic scent construction. \\

        \textbf{E5} &
        Food science and analytical chemistry R\&D scientist with experience in sensory evaluation, product development, and GC--MS-based flavor and aroma analysis. \\

        \textbf{E6} &
        Formally trained perfumery expert in the IFF--ISIPCA Scent Design and Creation program \cite{iff_isipca_scent_design}, with expertise in fragrance materials and descriptor-to-material mapping. \\

        \textbf{E7} &
        Perfumery trainee with academic training in biochemistry and neuroscience and master's-level professional perfumery training. \\

        \bottomrule
    \end{tabular}
\end{table}

To refine the candidate directions into a smaller set of meaningful and implementable modifiers, we conducted a design-oriented qualitative synthesis of the expert interviews. After familiarizing ourselves with the transcripts, we extracted statements evaluating candidate directions, describing how users might express editing intentions, or addressing material implementation. We organized these statements around 4 analytic criteria: (1) \textit{perceptual comprehensibility}, whether a direction was meaningful as an olfactory editing intention, (2) \textit{material feasibility}, whether it could plausibly be realized with available scent materials or compound families, (3) \textit{semantic and perceptual overlap}, whether it duplicated or blended into other candidates, and (4) \textit{cross-fruit transferability}, whether the semantic direction could plausibly be reused across fruits even when its physical realization required different materials or proportions. These criteria guided both the selection of directions and the scope of each operational modifier.

Given the experts' complementary backgrounds, we considered convergence, explicit disagreement, and implementation risk when making design decisions rather than treating the consultation as a majority vote. We retained directions repeatedly described as interpretable and plausibly implementable, merged closely related candidates, narrowed broad or culturally ambiguous labels, and deferred candidates with unresolved olfactory or cross-fruit applicability. For example, generic sweetness was narrowed to \textit{fruity-sweet} to specify the kind of sweetness the control was intended to address. Waxy, creamy, and lactonic qualities were consolidated because of their semantic and material overlap. Floral and citric/sour were deferred where disagreement or uncertainty remained about their suitability as reusable fruit-editing controls. The full candidate-by-candidate synthesis and design decisions are reported in Table~\ref{tab:modifier_synthesis_appendix} (Appendix).

\begin{table}[H]
    \centering
    \caption{\textbf{The 6 fruit scent modifiers implemented in ScentRemix.}
    Each modifier is paired with its primary intended perceptual target. The modifiers are neither independent perceptual axes nor a required vocabulary for users.}
    \label{tab:modifiers}
    \Description{Six scent modifiers and their intended perceptual targets. Green/unripe targets vegetal and immature-fruit qualities. Juicy/pulpy targets juiciness and interior fruit flesh. Fruity-sweet targets fruit-associated rather than dessert-like sweetness. Peel/zesty targets peel, essential-oil-like, bright, and zesty qualities. Waxy/lactonic targets waxy, lactonic, soft, and smooth qualities. Fermented/overripe targets ripe, overripe, and fermented-fruit characteristics. The modifiers are not independent perceptual axes and do not prescribe the vocabulary users must use.}
    \begin{tabular}{p{0.31\columnwidth} p{0.57\columnwidth}}
        \toprule
        \textbf{Scent Modifier} & \textbf{Primary Perceptual Target} \\
        \midrule

        Green / unripe &
        Green, vegetal, and immature fruit characteristics \\

        Juicy / pulpy &
        Perceptions associated with juiciness and interior fruit flesh \\

        Fruity-sweet &
        Sweet aromas associated with fruit itself rather than dessert-like sweetness \\

        Peel / zesty &
        Peel, essential-oil-like, bright, and zesty characteristics \\

        Waxy / lactonic &
        Waxy, lactonic, and soft or smooth fruit qualities \\

        Fermented / overripe &
        Ripe-fruit, overripe, and fermented characteristics \\

        \bottomrule
    \end{tabular}
\end{table}

Experts emphasized that users' language may refer to emotions, scenes, memories, or broader experiential qualities and therefore need not map one-to-one onto individual modifier controls. E2 described a user's description as potentially corresponding to \textit{``one or several components in combination.''} We distinguish a \textit{semantic editing direction}, an intended perceptual change, from an \textit{operational modifier}, a system-controlled editing unit used to pursue such changes, and its \textit{physical realization}, the materials and proportions used to instantiate it. This distinction separates what a requested change means, which controls are available to pursue it, and how those controls are materially implemented. A request may involve several modifiers, and modifier labels organize system control without prescribing the vocabulary users must adopt.

Experts also cautioned against treating candidate directions as mutually orthogonal or universally transferable across fruits (E4, E6, E7). A semantic direction such as green/unripe or peel/zesty may recur across fruits, while the compounds, proportions, and material strategies needed to realize it can differ. E7 illustrated this with juiciness: \textit{``Juiciness does not necessarily share the same basis across fruits. A juicy orange and a juicy peach are not, to me, the same molecular category.''} Juicy / pulpy was therefore retained as a meaningful experiential direction while this uncertainty was treated as a limitation on assuming a shared physical realization. More broadly, a semantic direction can be reconsidered for another scent base while its formulation and perceived effects require separate examination. The present system did not implement a separate formulation for every fruit.

This synthesis yielded 6 operational fruit scent modifiers (Table~\ref{tab:modifiers}). These modifiers are formulated odor sources rather than six individual chemicals. To make their intended impressions more concrete, Green/Unripe evokes freshly cut, leafy vegetation, Peel/Zesty evokes the bright aromatic character of fruit skin, and Waxy/Lactonic evokes a softer, creamy fruit note. These examples describe intended perceptual qualities rather than effects guaranteed when combined with a particular scent base. Their selection reflects a bounded design decision balancing perceptual meaning, overlap, and physical realizability rather than a popularity ranking of expert suggestions. The process also provides a worked example of how olfactory-interface research can move from broad semantic intentions toward a smaller set of operational controls. The same reasoning may be adapted in other contexts to consider which directions are useful to support, when related concepts should be combined or narrowed, and which assumptions require further perceptual testing.

To physically instantiate these modifiers, we adapted material formulations developed with input from E6 into independent modifier odor sources. Each modifier was prepared as a stock solution using 3-methoxy-3-methyl-1-butanol (MMB) as the solvent and applied to a cotton carrier. The same modifier sources could be combined with either scent-base type during display. Detailed formulations are provided in the Supplementary Materials.

\subsection{Preliminary Perceptual Pretest of the Modifiers}

Before system integration, a small, descriptive perceptual pretest checked the intended semantic tendencies of the 6 prepared modifier stimuli. This was a preliminary stimulus check, not a validation of a comprehensive fruit-odor scale or perceptually independent dimensions. Eight participants with self-reported normal olfaction (4 men and 4 women, aged 25--35 years) evaluated all 6 modifiers individually, without captured or commercial scent bases, in randomized order. Participants rested briefly and could smell their own skin between samples. Each sample was rated on 7-point scales for all 6 target semantics listed in Table~\ref{tab:modifiers}.

We examined raw rating profiles and compared each target sample's mean rating on its intended semantic direction (\textit{Target}) with the other 5 samples' mean rating on that direction (\textit{Others}). \textit{Others} was averaged first within participant and then across participants. Supporting target-versus-rest comparisons used one-sided exact sign-flip permutation tests with Benjamini--Hochberg correction across the 6 contrasts.

\begin{table}[H]
    \centering
    \caption{\textbf{Descriptive ratings from the preliminary perceptual pretest ($N=8$).}
    Target and Others report mean 7-point ratings on each modifier's corresponding semantic direction. $^{*}$ indicates a significant target-versus-rest contrast after Benjamini--Hochberg correction ($p_{\mathrm{adj}}<.05$).}
    \label{tab:modifier-pretest}
    \Description{Mean seven-point semantic ratings from a preliminary perceptual pretest with eight participants. Each intended target sample is compared with the average of the other five samples on the same semantic dimension. Target and other-sample means are, respectively: green/unripe, 5.50 and 3.38; juicy/pulpy, 5.12 and 4.40; fruity-sweet, 5.12 and 4.50; peel/zesty, 5.38 and 4.40; waxy/lactonic, 4.88 and 4.00; and fermented/overripe, 4.62 and 3.00. All target means are higher. Asterisks indicate significant target-versus-rest contrasts after Benjamini–Hochberg correction at adjusted p below .05; all contrasts except fruity-sweet meet this threshold.}
    \begin{tabular}{lrr}
        \toprule
        \textbf{Modifier} &
        \textbf{Target} &
        \textbf{Others} \\
        \midrule
        Green / unripe        & 5.50$^{*}$ & 3.38 \\
        Juicy / pulpy         & 5.12$^{*}$ & 4.40 \\
        Fruity-sweet          & 5.12       & 4.50 \\
        Peel / zesty          & 5.38$^{*}$ & 4.40 \\
        Waxy / lactonic       & 4.88$^{*}$ & 4.00 \\
        Fermented / overripe  & 4.62$^{*}$ & 3.00 \\
        \bottomrule
    \end{tabular}
\end{table}

All 6 target samples scored higher on their corresponding semantics than the average of the other 5 samples (Table~\ref{tab:modifier-pretest}). Five contrasts were significant after correction, while fruity-sweet showed smaller positive separation. Statistical significance was not used to retain or remove modifiers in this descriptive pretest. Fruity-sweet had already been retained during expert refinement as a meaningful, materially actionable direction specifically for fruit-associated rather than dessert-like sweetness (E3, E6, E7). The results provided preliminary support for the stimuli's intended meanings without establishing perceptual independence.

The pretest also indicated overlap, including green / unripe with peel / zesty and juicy / pulpy with fruity-sweet. We discussed these patterns with E6, who had suggested the initial formulations and considered such co-occurrence plausible, noting that \textit{``these qualities can influence one another. For example, when a fruit becomes overripe, it also tends to be perceived as sweeter.''} We therefore retained the formulations as semantically biased, potentially overlapping authoring directions without optimizing their perceptual separation.

\subsection{Preparing 2 Types of Scent Bases}
\label{sec:scent_bases}

\begin{figure}[H]
    \centering
    \includegraphics[width=\columnwidth]{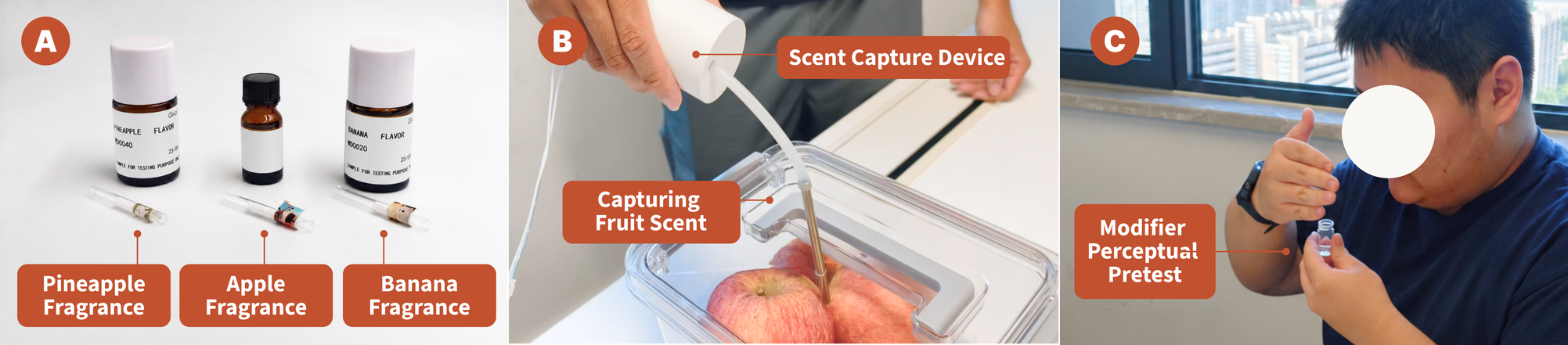}
    \caption{\textbf{Scent materials and preparation procedures.}
    (a) Commercial fragrances for pineapple, apple, and banana.
    (b) Capturing scent from a real fruit.
    (c) Preliminary perceptual pretest of the prepared modifiers, which provide additional odor sources for editing either scent base.}
    \Description{Three photographs of scent materials and preparation. Panel A shows commercial pineapple, apple, and banana fragrance bottles with prepared scent tubes. Panel B shows a handheld capture device drawing odor from apples inside a transparent chamber through a sampling tube. Panel C shows a participant smelling a modifier sample during the preliminary perceptual pretest.}
    \label{scent_materials}
\end{figure}

We prepared 2 types of scent bases: scents captured from real fruits and commercial fruit fragrances. Following expert suggestions that different fruit categories may differ in odor composition and modification logic, we selected \textbf{apple, banana, and pineapple} to examine the same 6 modifiers across multiple fruit bases. Both scent-base types served as editing starting points. Commercial fragrances were treated as a second, readily available odor source rather than as standards or ground-truth representations of real fruit odors. Figure~\ref{scent_materials} summarizes the scent materials, capture procedure, and preliminary modifier pretest.

Except for thermal conditioning of the adsorption tubes, all scent preparation, fruit-odor capture, and material-loading procedures were conducted at approximately $25\,^{\circ}$C.

For the captured fruit scents, we followed prior adsorption-based capture and scent-display approaches~\cite{lee2026scentecho} using a graphitized carbon adsorbent. To minimize residual odor and provide a consistent starting condition, each adsorption tube was thermally conditioned before sampling at $300\,^{\circ}$C for 1~hour under a nitrogen purge at 0.1~L/min. Fruits were purchased from local markets and used at a typical ready-to-eat stage, with obviously unripe, overripe, or spoiled specimens excluded. Ripeness was not otherwise instrumentally standardized.

For each capture, a fruit was placed in an approximately $27 \times 18.5 \times 14.5$~cm headspace chamber. A 6~V pump drew the fruit headspace through a stainless-steel adsorption tube packed with the adsorbent at approximately 1~L/min for 3~minutes. The adsorption tubes had an outer diameter of 6~mm and an inner diameter of 5~mm. All fruit-scent tubes were freshly prepared on the day of use and used for scent display within the same day.

For the commercial scent bases, we used corresponding apple, banana, and pineapple fragrances from Givaudan without additional dilution. For each use, $2.5~\mu$L of the corresponding fragrance was deposited onto a cotton carrier and placed inside an epoxy-resin odor tube. These tubes had the same 6~mm outer diameter and 5~mm inner diameter as the adsorption tubes, allowing both scent-base types to interface with the same scent display system.

\section{ScentRemix: Design and Implementation}

\begin{figure}[t]
    \centering
    \includegraphics[width=\columnwidth]{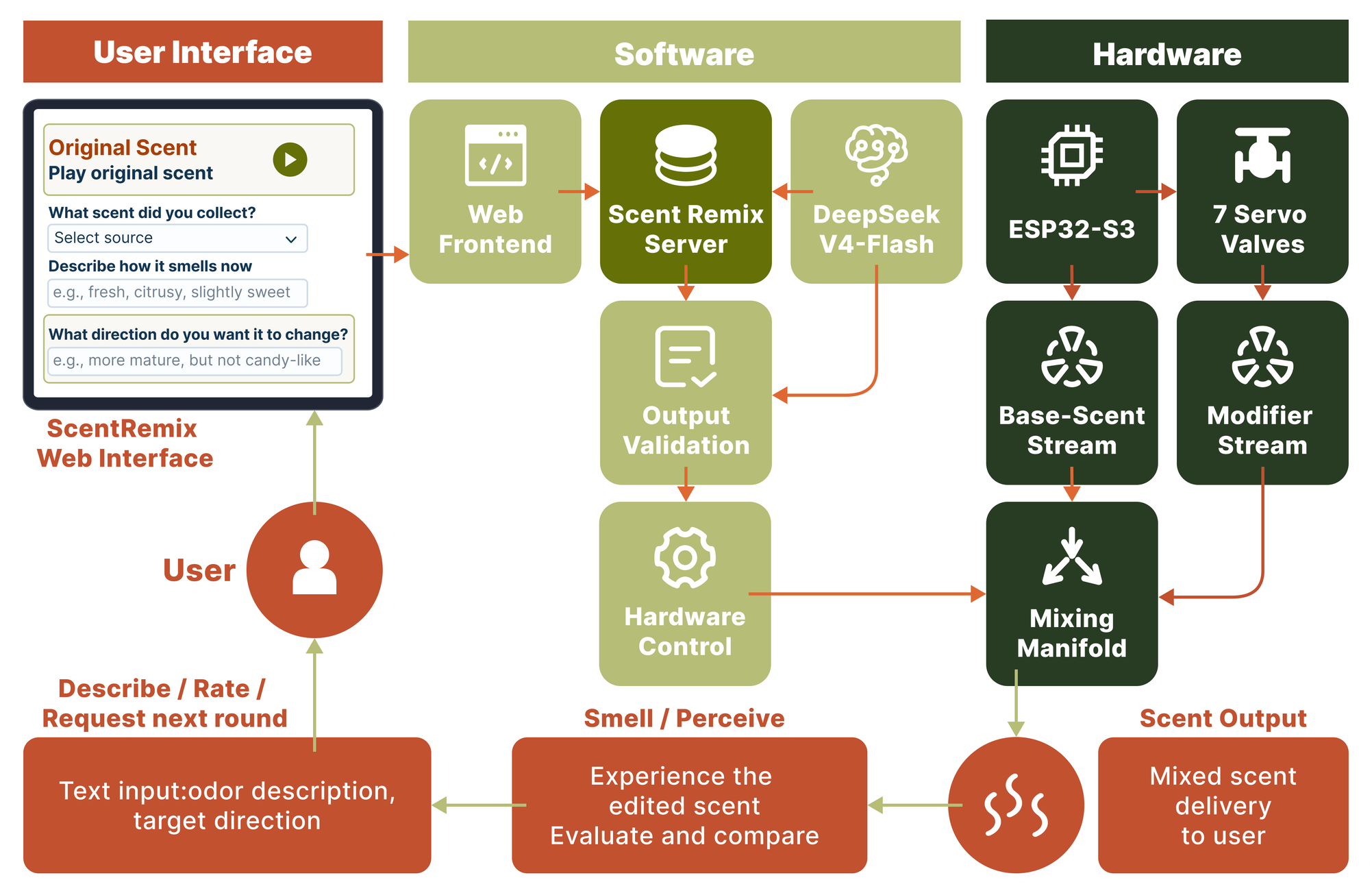}
    \caption{\textbf{System architecture of ScentRemix.}
    The interface collects intentions and feedback. An LLM proposes modifier channel-control weights, which are deterministically validated and converted into hardware commands. The display combines scent-base and modifier streams, and users smell and evaluate each version to guide subsequent edits.}
    \Description{System architecture connecting the user interface, software, and hardware. Users select a scent base, describe its current smell, and request a change. The web frontend and server communicate with DeepSeek-V4-Flash; model outputs pass through validation and hardware-control modules. The hardware includes an ESP32-S3 controller, seven servo valves, a scent-base stream, and a modifier stream that converge at a mixing manifold. The resulting scent is delivered to the user, who smells, evaluates, and describes it before requesting another edit, completing the feedback loop.}
    \label{fig:system_architecture}
\end{figure}

ScentRemix preserves an existing scent as a perceptual reference while supporting language-guided modification, repeated smelling, and comparison across versions. The system combines a web interface, an LLM-assisted control layer, session and command management, and a multi-channel olfactory display. As Figure~\ref{fig:system_architecture} shows, users describe a desired change. The software converts it into validated modifier channel-control weights. The hardware combines a fixed scent-base stream with a configurable modifier stream. And users smell, evaluate, and refine the resulting version.

The architecture separates semantic interpretation from deterministic device control: the LLM interprets editing intentions and proposes adjustments within the available modifiers, while output validation, session-state management, device communication, and actuator control remain deterministic. The study deployment used DeepSeek-V4-Flash with a temperature of 0.0 and a maximum output length of 4,096 tokens, together with the 6 modifiers developed in Section~\ref{sec:modifier_development} and apple, banana, and pineapple scent bases.

\subsection{Multi-Channel Olfactory Display}

\begin{figure}[H]
    \centering
    \includegraphics[width=\columnwidth]{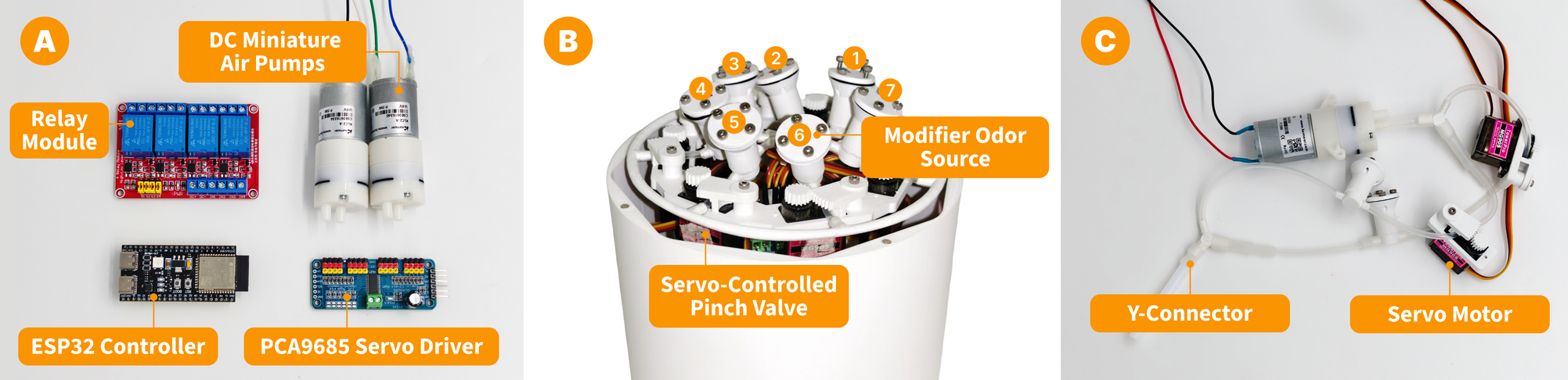}
    \caption{\textbf{Hardware implementation of ScentRemix.}
    (a) ESP32 controller, relay module, PCA9685 servo driver, and 2 DC miniature air pumps.
    (b) Internal layout of modifier odor sources and servo-controlled pinch valves.
    (c) Close-up of the Y-connector and servo-controlled pinch valve for airflow control.}
    \Description{Three photographs of the ScentRemix hardware. Panel A identifies the ESP32 controller, relay module, PCA9685 servo driver, and two miniature air pumps. Panel B shows the circular internal layout of seven numbered channel assemblies and servo-controlled pinch valves. Panel C shows tubing, a Y-connector, and servo-driven pinch mechanisms that regulate airflow by compressing the tubing.}
    \label{hardware_implementation}
\end{figure}

The ScentRemix display uses 2 identical 6~V pumps for a fixed scent-base stream and a configurable modifier mixture stream, merged before the outlet. The modifier stream contains 7 branches---6 modifier sources and 1 blank-air channel---so blank air can reduce modifier influence without changing the base stream. Figure~\ref{hardware_implementation} shows the main components and pinch-valve mechanism.

Each modifier and blank-air branch uses a miniature servo to compress flexible tubing in a custom 3D-printed pinch mechanism, keeping odorized airflow inside the tubing and separate from the actuator. Each branch receives a calibrated logical control value from 0 to 100 mapped between open and closed servo positions. These are repeatable relative channel controls, not exact airflow percentages, gas-phase concentrations, or perceptual intensities.

\paragraph{\textbf{Preliminary Manipulation Check of Servo-Based Odor Modulation.}}
Before the main study, a manipulation check examined whether different control levels produced perceptible intensity differences rather than a complete psychophysical mapping. Data from 10 participants (5 men and 5 women, 22--51 years, $M=29.9$) were included. Participants experienced randomized control values of \textbf{10, 50, and 90} and rated intensity on a 7-point scale. Mean ratings were \textbf{2.70, 5.50, and 6.20} for control values 10, 50, and 90, respectively. All participants rated 50 and 90 above 10 and identified 10 as weakest, supporting relative modulation without establishing a linear mapping to airflow or perceived intensity.

\subsection{Mapping Editing Intent to Modifier Controls}

ScentRemix uses DeepSeek-V4-Flash to translate users' semantic editing intentions into device-executable modifier controls. For the first round, the model receives the current scent base, the user's description of it, the intended change, descriptions of the available modifiers, and predefined mapping examples. Later rounds additionally include the previous control configuration and latest feedback.

The system prompt restricts outputs to the 6 operational modifiers and blank-air channel, requires normalized channel-control weights that sum to 100, and encourages conservative adjustments so that modifiers supplement rather than replace the scent base. These 0--100 weights are control parameters, not physical mixture percentages or odorant concentrations. The model returns structured weights with a brief rationale and adjustment strategy. Deterministic logic then verifies available channels, valid values, and the sum-to-100 constraint, regenerating invalid outputs. Thus, semantic interpretation and adjustment strategy are model-driven, while numerical validation, device-state management, and servo control remain deterministic.

Although users are not restricted to the six modifier labels, the system can only operate through the available controls. When a request does not directly correspond to these modifiers, the LLM attempts to approximate the intended change by combining or adjusting existing modifiers, guided by their functional descriptions and predefined mapping examples. For example, a more bitter or astringent impression may be approximated by combining Green/Unripe and Peel/Zesty, while a drier impression may be approached by reducing Juicy/Pulpy when that modifier is active. Such mappings do not guarantee that the requested perceptual change can be achieved, particularly when it involves removing characteristics of the fixed scent base.

\subsection{Iterative Editing Interaction}

\begin{figure}[H]
    \centering
    \includegraphics[width=\columnwidth]{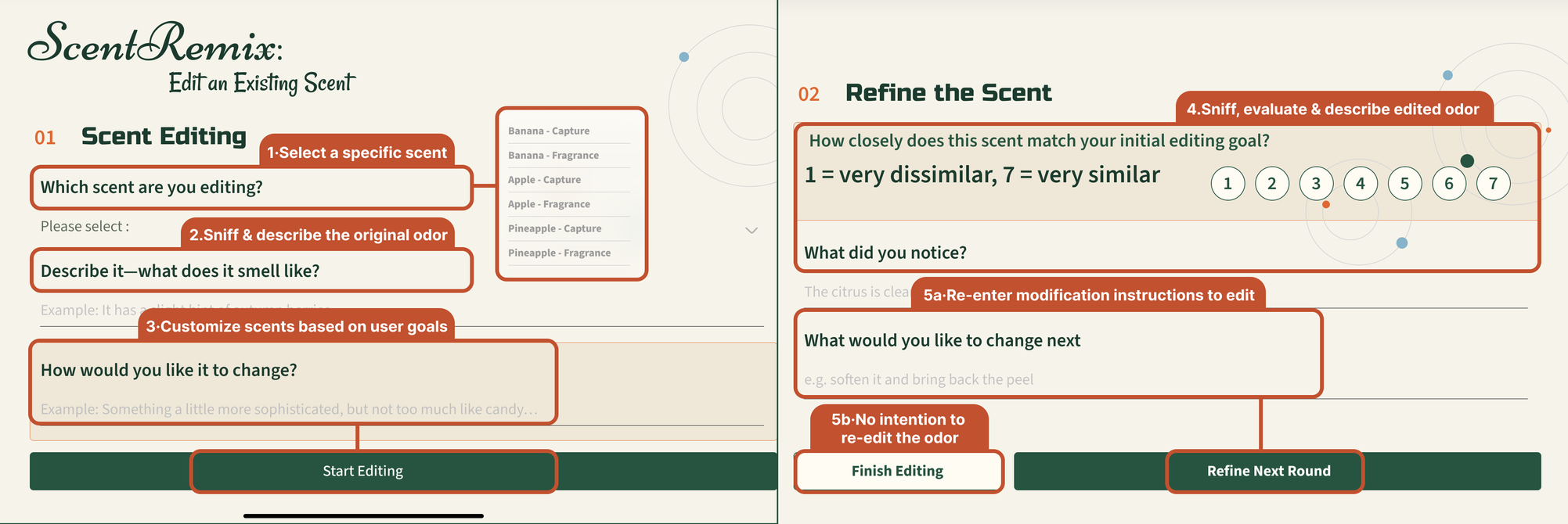}
    \caption{\textbf{ScentRemix interface and iterative scent-editing workflow.}
    Users first (1) select one of six base scents, (2) smell and describe the original odor, and (3) express their desired modification in natural language. After ScentRemix generates an edited scent, users (4) smell, evaluate, and describe the result, including rating how closely it matches their initial editing goal on a 1–7 scale. They may then either (5a) provide a new request to refine the scent in another round or (5b) finish the editing process. Orange annotations indicate the sequence of interaction steps.}
    \Description{Two-panel interface showing the scent-editing workflow. On the left, users select one of six scent bases—captured scents or commercial fragrances for apple, banana, and pineapple—describe the original smell, and enter a desired change before selecting Start Editing. On the right, users smell the edited scent, rate its similarity to their initial goal from 1, very dissimilar, to 7, very similar, and describe what they notice. They can enter another request and select Refine Next Round, or select Finish Editing. Numbered orange annotations indicate the sequence and the choice between continuing and finishing.}
    \label{scentremix_interface}
\end{figure}

ScentRemix treats editing as an iterative rather than one-shot process. As shown in Figure~\ref{scentremix_interface}, users select a scent base, describe it, and express a desired change in natural language. After each edited version, they rate similarity to the initial editing goal on a 7-point scale (\textbf{1 = ``very dissimilar,'' 7 = ``very similar''}) and describe what they perceive, including when the rating reaches 7.

Each editing task maintains an independent session state containing the fixed initial goal, round-by-round control configurations, ratings, and perceptual feedback. For subsequent versions, the model receives the initial goal, previous control configuration, and latest user feedback. For example, ``still too green'' is interpreted as a further adjustment toward an initial goal of ``more ripe,'' rather than as a replacement goal. Participants were explicitly instructed to rate each version against the initial goal.

Participants could end the task whenever they wished, but each task was limited to a maximum of three editing rounds. For every round, the system stored the model input, raw output, final control configuration, participant rating, and textual feedback for the interaction-log analyses.

\section{User Study}

\begin{figure}[H]
    \centering
    \includegraphics[width=\columnwidth]{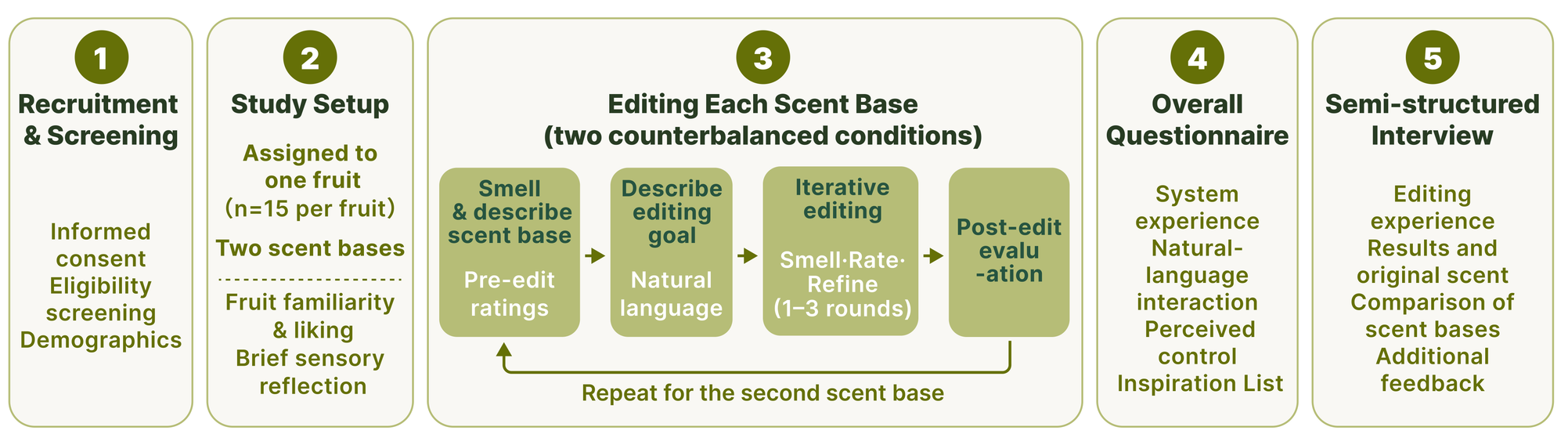}
    \caption{\textbf{Overview of the user study procedure.}
    Each participant worked with 1 fruit in 2 counterbalanced conditions: captured scent and commercial fragrance. Each condition comprised base evaluation, goal formulation, up to 3 editing rounds, and final evaluation. A system questionnaire and semi-structured interview followed both conditions.}
    \Description{Five-stage user-study procedure. First, participants complete informed consent, eligibility screening, and demographic questions. Second, each is assigned one fruit, with 15 participants per fruit, and reports familiarity, liking, and brief sensory reflections. Third, participants complete two counterbalanced scent-base conditions; each includes smelling and describing the base, pre-edit ratings, a natural-language editing goal, one to three rounds of smelling, rating, and refinement, and post-edit evaluation. Fourth, an overall questionnaire assesses system experience, natural-language interaction, perceived control, and the inspiration list. Fifth, a semi-structured interview explores editing experiences, relationships between original and edited scents, and comparisons between scent bases.}
    \label{procedure}
\end{figure}

We conducted a mixed-methods user study to examine how non-experts formed editing intentions, evaluated edited results, and experienced different scent bases and system boundaries. Participants edited both captured fruit scents and commercial fruit fragrances using ScentRemix. We analyzed interaction logs, questionnaires, and semi-structured interviews. Figure~\ref{procedure} summarizes the procedure.

\subsection{Participants}

The study included 45 participants recruited through online and offline channels, comprising 20 men and 25 women aged 18--47 years ($M=27.1$, $SD=7.1$). Participant identifiers retain their original recruitment numbers and are therefore not consecutive.

Before participation, participants completed a screening questionnaire covering current olfactory condition, recent nasal or olfactory changes, and known allergies or notable discomfort related to the fruits or fragrance materials used. The study received ethics approval from Tsinghua University. All participants provided informed consent for the collection of questionnaire responses, interaction logs, and interview recordings, and all data were anonymized for analysis.

\subsection{Study Design}

The study involved 3 fruits and 2 scent-base types. Each participant worked with 1 fruit and edited both its captured scent and commercial fragrance, making scent-base source a within-subject factor and fruit category a between-subjects factor. Apple, banana, and pineapple were each assigned to 15 participants.

The same 6 modifiers and editing mechanism were used in both conditions. Condition order was counterbalanced, with 23 participants completing the commercial-fragrance condition first and 22 completing the captured-scent condition first. Each condition involved evaluating the scent base, forming an editing goal, completing up to 3 rounds of natural-language editing, and evaluating the final result.

\subsection{Study Materials}

The study used the 2 scent bases and 6 modifiers described above. To maintain sufficient odor release across consecutive sessions, modifier materials were replenished every other day using the same dosage as in the initial preparation.

We also prepared an inspiration list of 27 odor-related descriptors derived from odor wheels and prior literature \cite{dalton2008use,lawless2012mccormick,gutierrez2018predicting,horberg2022semantic}. The terms covered perceptual directions related to the 6 modifiers and included brief definitions. The list served only as an optional aid for imagination and expression. Participants could freely describe goals beyond the provided vocabulary. The complete list appears in Table~\ref{tab:fruit-scent-descriptors} in the Appendix.

\subsection{Measures}
\label{sec:measures}

All questionnaire and within-session similarity ratings used 7-point scales. Complete questionnaire items are provided in the Supplementary Materials.

Before editing, participants rated their familiarity with and liking of the assigned fruit and its odor. Within each scent-base condition, they completed the same 9 scent-evaluation items before and after editing: perceived intensity, arousal, pleasantness, naturalness, romantic feeling, freshness/vitality, comfort, strong impression, and feeling down or unwell. These included basic perceptual judgments and odor-emotion measures adapted from prior work and the Geneva Emotion and Odor Scale (GEOS) \cite{bensafi2002autonomic,chrea2009mapping}.

After each condition, participants rated goal alignment with the initial editing goal and source-feature retention from the original scent base. During editing, each version was separately rated for similarity to the initial goal on a 7-point scale (1 = very dissimilar, 7 = very similar). Goal alignment and round-level similarity were therefore distinct measures collected at different stages.

After both conditions, participants answered 3 system-related items concerning goal expression in their own language, ease of understanding and use, and perceived control over the editing direction. They also rated whether the inspiration list helped them imagine editing directions and express their editing goals.

\subsection{Procedure}

Each visit lasted approximately 45--60 minutes, including about 20--30 minutes of system interaction and 25--30 minutes of semi-structured interview. The study was conducted indoors at approximately $25^\circ$C. After consent, screening, and familiarity and liking ratings, participants completed a brief open-ended reflection on sensory impressions, scenes, or memories associated with the assigned fruit. This was intended to activate prior experience without imposing a standardized target. Participants could consult the inspiration list, but the experimenter did not recommend specific directions.

Participants then completed the 2 scent-base conditions in counterbalanced order. Both included information about scent provenance. For captured scents, participants were briefly introduced to the fruit-scent capture process, while the editing stimulus had been prepared in advance using the approximately 3-minute procedure described in Section~\ref{sec:scent_bases}. For commercial fragrances, participants were told that the materials were supplied by Givaudan, introduced as an internationally established fragrance supplier.

In each condition, participants smelled and rated the scent base, described it, and formulated an initial editing goal through the ScentRemix interface (Figure~\ref{scentremix_interface}). Each scent presentation lasted approximately 5~seconds, with additional presentations available on request. After each edited version, participants rated its similarity to the initial goal and described what they perceived. Participants could complete up to three editing rounds per task.

\begin{figure}[t]

    \centering

    \includegraphics[width=\columnwidth]{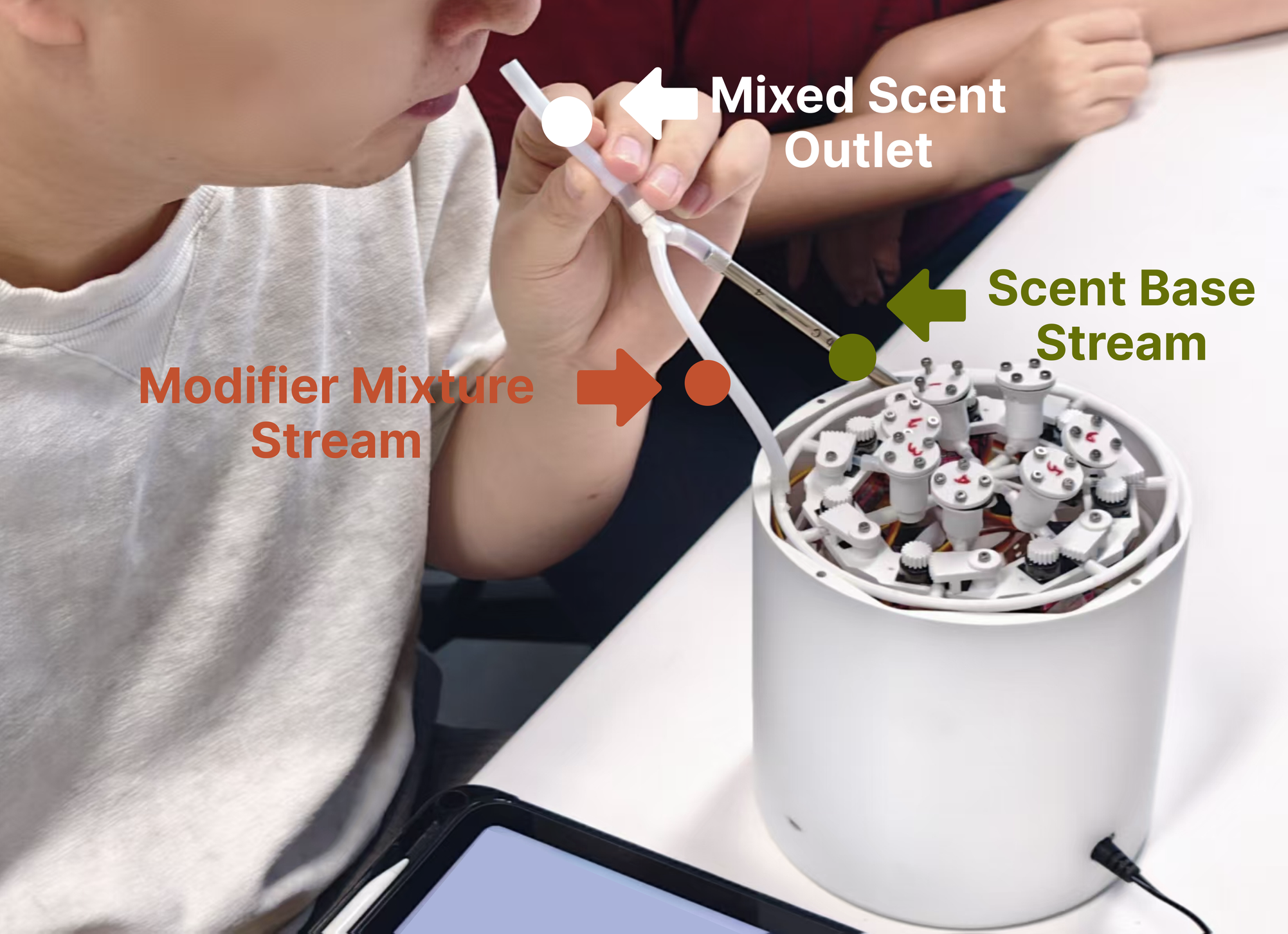}

    \caption{\textbf{ScentRemix in the user study.}
    A participant smells an edited scent through the device outlet.}

    \Description{Photograph of a participant holding the ScentRemix outlet near their nose during the study. Annotated arrows identify the separate scent-base and modifier-mixture streams, which join at a connector before reaching the mixed-scent outlet. The open cylindrical device beside the participant reveals its internal channel assemblies.}

    \label{user_study_session}

\end{figure}

Ratings and feedback created an interval of at least approximately 1~minute between presentations, and the room was ventilated between scent-base conditions to reduce residual odor. Participants completed the post-edit evaluation after each condition. Figure~\ref{user_study_session} shows an edited-scent presentation during the study.

After both conditions, participants completed the overall system-experience questionnaire and a semi-structured interview about their editing experience, relationships between edited and original scents, differences between scent bases, perceived system boundaries, and potential use scenarios. The interview also asked whether exposure to the fruit-scent capture process had influenced their judgments.

\subsection{Data Analysis}

We analyzed round-level interaction records, questionnaire responses, and semi-structured interviews.

\paragraph{Interaction records.}

The analysis included all 230 editing rounds with valid similarity ratings from 90 scent-base sessions completed by 45 participants. Each rating assessed the current version against the participant's initial editing goal. The records also contained open-text feedback and final channel-control settings. The quantitative analysis used only the similarity ratings. We additionally examined three illustrative editing sequences by linking Requests, recorded control settings, ratings, and subsequent perceptual descriptions. These examples were used to make the interaction process traceable, not to estimate corpus-wide request-to-control relationships or attribute perceptual changes to individual channels.

Sessions were grouped by their number of editing rounds: 8 had one round, 24 had two, and 58 had three. Within each group, we averaged each participant's available session ratings at each round so that their sessions were not treated as independent observations. This yielded 22 participants for the two-round comparison and 39 for the three-round comparisons. We used paired Wilcoxon signed-rank tests to compare Rounds~1 and~2 in the two-round group, and both adjacent-round pairs in the three-round group, with Holm correction across the three comparisons. One-round sessions contributed only descriptively.

\paragraph{Questionnaires.}
Each questionnaire item was analyzed separately. For the nine repeated scent-evaluation items in Section~\ref{sec:measures}, we calculated each participant's change score for each source, \(\Delta=\mathrm{After}-\mathrm{Before}\). We examined changes within each source and directly compared the two source-specific changes within participants. We also averaged the two changes within participant to characterize overall change; comparisons across fruits were exploratory.

Inference used permutation tests with 200,000 permutations per test. Mean changes were reported with participant-level percentile 95\% bootstrap confidence intervals based on 30,000 resamples. The participant was the unit of inference, and paired observations remained together during resampling. For the reported pre--post comparisons, Holm correction was applied separately across the nine within-source tests for commercial fragrances, the nine within-source tests for captured scents, and the nine paired source-contrast tests \cite{holm1979simple}. Intensity and arousal had no inherently preferable direction; increases or decreases were interpreted in relation to the editing goal.

For the reported midpoint comparisons, goal alignment and source-feature retention were each averaged across a participant's two tasks and tested against the scale midpoint of 4, with Holm correction across these two tests. Their joint distribution was summarized at the session level to describe how alignment and retention co-occurred. The three system-related items and two inspiration-list items, collected once after both tasks, were summarized individually using response distributions and means.

\paragraph{Semi-structured interviews.}

We conducted a framework-guided inductive thematic analysis \cite{braun2006using,fereday2006demonstrating}. The research questions and interview topics served as sensitizing concepts for the initial organization of the material without imposing a fixed coding scheme. Transcripts were segmented into meaning units, and codes were developed from participants' accounts.

Three researchers each coded a different subset of 15 interviews, and a fourth integrated the subsets. Related codes were consolidated within each subset. Integration merged synonymous codes, split broad categories, and preserved distinctions between editing stages or functions, using explicit code definitions to support comparison. Supporting, contradictory, limiting, and atypical cases informed revisions to the initial organization and the development of final themes. For example, accounts concerning goal alignment and evaluation criteria linked P32's emphasis on prompt fulfillment with P30's recognition of requested changes despite liking the two results differently. This comparison supported distinguishing request fulfillment from personal liking. P30's lower rating for the less-liked result also cautioned against treating these criteria as unrelated. Because researchers coded different interview subsets, we do not report inter-coder reliability statistics.

Relevant question--answer passages in 29 earlier interviews were revisited to clarify specific cross-case distinctions. This targeted review did not constitute complete recoding of the corpus under the final structure. Coded excerpts remained linked to their transcript locations and surrounding context. We distinguished actual study experiences, retrospective explanations, and imagined future uses. Participants' explanations of unexpected results were treated as interpretations rather than verified causes. Ambiguous excerpts, unclear speaker attribution, and insufficiently supported interpretations were excluded from core claims.

\section{Findings: Editing Existing Scents}

Editing an existing scent involves deciding what to change, what to retain, and what makes the result worthwhile. We first present questionnaire responses and ratings across editing rounds to describe editing outcomes, iterative progress, and system experience. Semi-structured interviews then provide a closer account of how participants worked from the starting scent, refined requests through smelling and rephrasing, and judged an outcome beyond whether it fulfilled a request. They also describe where edits fell short of expectations and how participants made sense of these mismatches.

\subsection{Quantitative Results}
\label{sec:quantitative-results}

\begin{figure*}[!t]
\centering
\includegraphics[width=\textwidth]{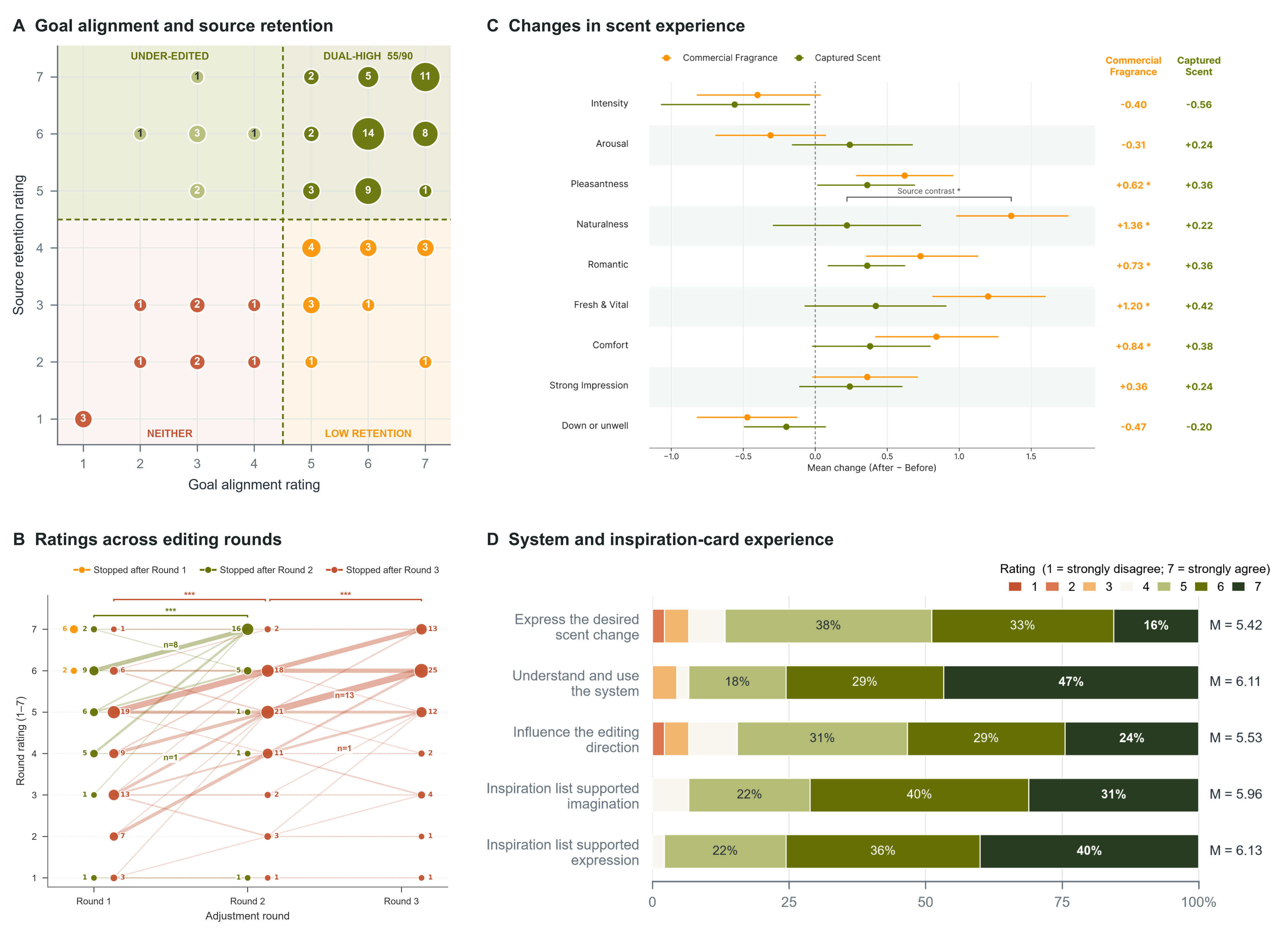}

\caption{Quantitative results from 45 participants. \textbf{A} Final goal-alignment and source-feature retention ratings for 90 sessions; circle area and numbers count sessions. Shaded regions separate scores 1--4 from 5--7 and are descriptive groupings. \textbf{B} In-task ratings of similarity to the initial goal. Node area and labels count sessions; line width counts transitions. ``Stopped after'' labels denote the last retained round. Stars mark participant-level paired comparisons with Holm correction across three tests (\(***p<.001\)). \textbf{C} Mean after-minus-before changes, with participant-level percentile 95\% bootstrap intervals. Stars mark within-source permutation tests, corrected across nine items; the bracket marks the direct paired source contrast (\(*p<.05\), Holm-adjusted). ``Fresh \& Vital'' refers to feeling refreshed and energized. \textbf{D} Seven-point agreement distributions and means for five separate items, collected after both tasks; the inspiration-card heading refers to the inspiration list.}
\label{fig:quantitative-results}
\ifdefined\Description
\Description{Four panels summarize results from 45 participants completing 90 scent-editing sessions. Panel A plots final goal alignment horizontally and source-feature retention vertically on seven-point scales; circle size and labels indicate session counts. Fifty-five sessions scored at least 5 on both measures, 16 scored high on alignment only, eight scored high on retention only, and 11 scored 4 or below on both. Panel B traces similarity-to-goal ratings across rounds for eight one-round, 24 two-round, and 58 three-round sessions. Node size indicates session counts and line width indicates transition counts. Ratings generally rise, although some remain unchanged or decrease; all three tested adjacent-round comparisons have Holm-adjusted p below .001. Panel C shows mean after-minus-before changes in nine scent-experience measures, with 95 percent bootstrap confidence intervals. Commercial fragrances show significant increases in pleasantness, naturalness, romantic feeling, freshness/vitality, and comfort; captured scents show no significant changes after correction. Naturalness is the only significant difference in change between sources. Panel D shows seven-point agreement distributions, with ratings of 5 to 7 dominating all five items. Means are 5.42 for expressing desired changes, 6.11 for understanding and using the system, 5.53 for influencing editing direction, 5.96 for inspiration-list support for imagination, and 6.13 for support for expression.}
\fi
\end{figure*}

Figure~\ref{fig:quantitative-results} summarizes editing outcomes, progress across successive versions, changes in scent experience, and participants' experience of guiding the edit.

\paragraph{Reaching the goal while retaining the starting scent.}
Mean final goal alignment was 5.40, and mean source-feature retention was 5.12; both exceeded the scale midpoint of 4 (both adjusted \(p<.001\)). In 55 of 90 sessions (61.1\%), both ratings were at least 5, placing these outcomes in the upper-right region of Figure~\ref{fig:quantitative-results}A. Sixteen sessions combined alignment scores of 5--7 with retention scores of 1--4, while eight showed the reverse.

The frequent coexistence of goal alignment and source-feature retention fits the intended experience of editing: users could approach a desired result while retaining a recognizable connection to the starting scent. The outcomes with higher alignment and lower retention also indicate that approaching a goal did not always require preserving the source to the same degree.

\paragraph{Getting closer to the goal through successive versions.}
Figure~\ref{fig:quantitative-results}B shows how similarity to the initial goal changed within continuing sessions. Mean ratings rose from 5.09 to 6.32 in the two-round group, and from 3.96 to 4.89 and then 5.56 in the three-round group. All three adjacent-round comparisons were significant (all adjusted \(p<.001\)). The observed trajectories are consistent with users moving closer to their goals through successive revisions. Smelling each version gave them a concrete result against which to reconsider the direction or amount of the next adjustment; the interviews below examine how they made these judgments.

\paragraph{Improving the experience of the scent.}
Figure~\ref{fig:quantitative-results}C compares ratings before and after editing. Commercial fragrances showed significant increases in pleasantness (+0.62), naturalness (+1.36), romantic feeling (+0.73), feeling refreshed and energized (+1.20), and comfort (+0.84), after correction for multiple comparisons. Captured scents showed smaller positive mean changes on these items, but none was significant after correction.

Naturalness was the only item with a significant difference in change between sources (adjusted \(p<.05\)). Commercial fragrances rose from 3.56 to 4.91, while captured scents rose from 4.84 to 5.07, bringing the final means closer together. The larger naturalness gain for commercial fragrances may partly reflect their lower initial ratings and greater room for improvement. The amount of improvement therefore needs to be considered alongside the starting and final ratings.

\paragraph{Expressing intentions and guiding the edit.}
Participants rated the system positively for ease of understanding and use (\(M=6.11\)), expressing desired changes (\(M=5.42\)), and influencing the editing direction (\(M=5.53\); Figure~\ref{fig:quantitative-results}D). Ratings of 5--7 accounted for 93.3\%, 86.7\%, and 84.4\% of responses, respectively. The inspiration list also received positive ratings for supporting imagination (\(M=5.96\)) and expression (\(M=6.13\)).

These responses indicate that participants generally felt able to express and guide an edit while the system handled formulation. The inspiration-list ratings further suggest that participants valued help with both imagining a change and putting it into words. Together, these items describe participation at different stages: developing an intention, expressing it, and feeling able to influence the result.

\subsection{How the Starting Scent Shaped Editing Intentions}

Existing scents gave participants a starting point that they could directly smell and work from, leading them to begin editing in different ways. Some participants identified characteristics they already liked in the scent base and wanted to retain or further strengthen them (P04, P05, P08, P15, P19, P27, P39). Others compared the current scent base with a scent they had previously imagined or remembered (P01, P07, P31, P33, P36, P45). Some participants also found that the base contained characteristics that were difficult to reduce through editing (P22, P24, P26, P28, P31). These situations were not mutually exclusive. As P31 described, \textit{``Having a base for the blending process... gives you better guidance.''} At the same time, the same scent base could contain qualities worth developing while also introducing characteristics that required continued adjustment.

For some participants, editing intentions emerged from qualities they already found appealing in the scent base. Recalling the commercial fragrance, P05 described it as having \textit{``a trace of sweetness that I particularly liked.''} This sweetness became a starting point for further exploration. P05 wanted to strengthen this quality while also incorporating associations with ancient Greek, Italian, and Mediterranean cultures that they had recently been exploring. Other participants entered the editing process with a clearer target and judged the current scent in relation to that target. For example, P28 had already imagined a more natural scent that was closer to banana pulp and tried to move the scent toward this reference. When a base was already relatively close to the target, only minor adjustments seemed necessary. With a more tart and astringent base, however, P28 felt that the edited scent was gradually moving toward the desired mellow quality, while the underlying scent base remained difficult to overcome. As P28 explained, \textit{``The original scent may still be relatively strong, so it seems difficult to cover it up.''} Differences between scent bases could also turn a similar personal preference into different editing requests. P39 wanted a fresh and comfortable scent, but found the captured scent too faint and therefore wanted to strengthen it. When working with the stronger commercial fragrance, the same participant instead wanted to soften it.

Source information also influenced how participants understood their starting point. P28 reflected that knowing the first scent was a commercial fragrance led them to expect it to be farther from the natural fruit aroma they wanted, and therefore to expect more extensive modification. Knowing that the other scent had been captured from real fruit led them to expect a starting point that was already closer to the target. This retrospective account suggests that source information and the characteristics participants actually smelled jointly influenced how they understood the starting scent. Taken together, the role of an existing scent depended on its relationship to the participant's target. It could provide qualities worth developing, serve as a reference for comparison, or introduce characteristics that required continued adjustment. The scent base therefore influenced what participants wanted to preserve, which gaps they wanted to address, and how they approached subsequent editing.

\subsection{How Users Expressed and Refined Editing Requests}

Participants could not always directly translate perceived scent differences into clear editing requests. P01 described this difficulty directly: \textit{``I had hardly ever used language to describe this kind of fruit smell before... I just didn't have much vocabulary in my head to describe it.''} To express sensations that were difficult to name, participants drew on everyday sensory terms, concrete objects, actions, and cross-sensory experiences. P07 described the desired apple as \textit{``a crisp red apple, like one that has just been picked, washed, and bitten into... very natural, very crisp, tender and juicy.''} P02 similarly used texture and motion to describe the desired change, asking for less sweetness, more acidity and wateriness, and an overall scent that felt less thick and more fluid. The inspiration list provided an additional scaffold for some participants. P28 found that terms such as ``velvety'' helped capture the desired effect, while ``peel-like'' and ``tart/astringent'' helped confirm characteristics they were already noticing. Through these familiar sensory references and supporting vocabulary, participants could gradually turn relatively vague impressions into more concrete editing requests.

After smelling a new version, participants continued to refine these requests. P07 reported maintaining the same overall target while further distinguishing intensity, sweetness, acidity, and wateriness. P08, in contrast, explained that the initial target had not been fully specified and that additional gaps became apparent only after smelling the edited result. Subsequent requests could also address problems introduced by an earlier modification. P01 initially asked for more sweetness, but later found that the increased sweetness also made the scent feel more artificial, prompting a request to reduce the overly sweet quality. Participants also used feedback to calibrate how much change they wanted. As P08 explained, \textit{``It is difficult to say the degree clearly. I can probably only say I want it a little sweeter... then when I smell it, I may feel it is too much and need to bring it back a little.''} These cases show that later requests could refine an existing target, identify a previously unspecified gap, compensate for an unwanted change, or adjust the magnitude of an edit. For example, after P04 found the requested grass note too faint (5/7), they asked for a stronger snapped-grass impression with some earthy character. The next recorded settings increased Green/Unripe from 8 to 18 and reduced blank air from 88 to 78. P04 then reported stronger grass and earthy notes and rated the result 7/7. This illustrates a traceable Request--control--perception sequence without attributing the perceptual change to a single modifier.

Deciding what to request next also depended on how participants interpreted the current version, and this judgment was not always settled after a single smell. P03 only noticed a desired autumn-leaf-like quality when smelling the same version again: \textit{``I did not notice it the first time. The second time, right at the end, I could immediately smell something like autumn leaves, and that was something I was very satisfied with.''} P40 similarly reported that a desired green-apple quality appeared near the end of one presentation, while smelling the version again produced a different impression. Repeated smelling could therefore change which characteristics became noticeable and, consequently, how participants decided whether further editing was needed.

Iterative smelling and feedback helped participants work around some of the difficulty of verbalizing scent. They did not need to specify a complete and precise target at the outset. Instead, they could begin with an approximate direction and progressively refine, supplement, or reverse their requests based on what they actually smelled. This turned difficult-to-articulate olfactory goals into a sequence of relative adjustments, providing non-expert users with a more accessible way to modify scent.

\subsection{How Users Evaluated Edited Scents}

Participants evaluated edited scents from several perspectives, including whether they perceived the intended change and felt that their requests had been addressed (P26, P30, P39), whether the scent approached the target they had in mind (P32, P40, P45, P46), and whether it felt pleasant or matched their personal preferences (P05, P30, P46). P32 clearly distinguished between fulfilling the task request and personally liking the result. During the study, P32 focused on whether the system had acted on the descriptions they provided, explaining, \textit{``I was considering the prompts I used to describe it, rather than simply whether the scent smelled good... I can only say that it followed my prompts, and I felt the result achieved my goal.''} When imagining owning and using such a system, however, P32 said they would pursue scents they actually liked because \textit{``the goal would be different.''} P30 similarly felt that both results had been adjusted according to their requests, while describing one as particularly pleasant and the other as only ordinary. P12 offered another example of these criteria diverging, finding the edited scent more comfortable while also perceiving it as slightly more chemical. These cases show that whether a request was addressed, whether the result smelled good, and whether it matched personal preference could lead to different judgments.

Participants also considered how the result related to the scent base and whether the retained characteristics were desirable. When invited to compare the scents, P01 described inheriting some qualities while adding others, whereas P03 described a new scent produced from the original. P22 recognized reduced sweetness as a correction but remained dissatisfied because an artificial quality they wanted to remove persisted. P45 wanted to reduce mature sweetness and move toward a tart, green-apple-like scent, explaining, \textit{``I know the base note was still a natural smell, but the very ripe and full-bodied fruit smell I noticed earlier was gone. Yes, that tartness was what I wanted.''} P02 placed little importance on preserving particular features and focused on a lighter overall scent balanced by other natural-smelling qualities. These accounts distinguish how participants understood the relationship between scents from whether the retained and changed characteristics matched their goals.

For some participants, evaluation also extended to whether the result connected with their own imagination and their participation in making it. P27 had tried to create a feeling of lying on a beach and drinking, and described the final scent as \textit{``really satisfying the image I had in mind.''} P02 connected the result both to liking the scent and to having participated in making it, explaining, \textit{``One reason is that it is a scent I like. Another is that I tuned it myself, so I feel it has something personal in it.''} P29 likewise described personal participation in the editing process as one reason for wanting to share the result with others. In these cases, participants' appreciation of an edited scent came from both what they smelled and how the resulting version related to their own preferences, imagination, and participation in the editing process.

Request fulfillment, desired feature retention, and personal liking could lead to different judgments. A version could also gain personal meaning through the participant's imagination and involvement in making it, so evaluation needs to consider both the perceived changes and the user's relationship with the result.

\subsection{When Edits Fell Short of Expectations}

Some participants noticed changes after editing, yet requested characteristics remained absent or unwanted qualities persisted. In P02's captured-pineapple sequence, a request for woody and watery qualities with less sweetness was followed by recorded settings shifting from Green/Unripe 12, Juicy/Pulpy 8, Fruity-Sweet 0, Peel/Zesty 3, Waxy/Lactonic 2, and blank air 75 to 0, 0, 6, 7, 8, and 79, respectively. P02 then perceived grass and earth, found the pineapple sweeter, and stated, \textit{``I could not smell any wood.''} In P07's commercial-apple sequence, requests for less sweetness and more acidity were followed by Fruity-Sweet decreasing from 3 to 1 while Green/Unripe increased from 8 to 12. P07 reported reduced sweetness but persistent artificiality. A subsequent dilution-oriented request reduced Fruity-Sweet to 0 and increased blank air from 70 to 75, yet the final version still lacked the desired crisp, juicy, natural impression. These traces show recorded adjustments alongside partial or unmet outcomes without attributing the perceived effects to individual modifier channels.

Other results moved in the intended direction but fulfilled only part of the request or changed more than expected. While editing the captured scent, P40 wanted the green, watery impression of a freshly washed green apple. They eventually felt that the apple smell was close to the target, but that the freshly washed impression was still missing. P39 initially found the captured pineapple scent fresh and comfortable but somewhat faint, and therefore wanted to strengthen it. After editing, however, they felt that it had become \textit{``a little too strong.''} These mismatches concerned both the particular qualities participants wanted and the degree of change.

Participants also tried to explain why a result fell short, although the cause could remain uncertain. P22 felt that the overall scent was approaching the target but continued to notice a characteristic they wanted to remove. Assuming that the system was functioning correctly, P22 wondered whether they had named that characteristic inaccurately and had therefore failed to communicate what they wanted to remove. P08 considered several explanations when reflecting on changes in their experience, suggesting, \textit{``Later on, maybe the concentration was lower, or maybe I had adapted to it.''} These accounts show how participants considered their wording, changes in the scent, and their own perception when trying to understand an unexpected result. Their explanations remained tentative, and the interviews do not establish the specific cause of an unmet request.

Edits fell short when desired characteristics did not emerge, unwanted qualities persisted, or changes fulfilled only part of a request or went too far. Participants could sometimes identify what was wrong with a result while remaining uncertain about why it had happened. Recognizing a mismatch therefore did not necessarily tell them how to bring the next edit closer to their goal.

\section{Envisioning Scent Editing in Everyday and Creative Activities}

Participants imagined adapting available scents to personal preferences and memories, using them in different everyday contexts, and incorporating them into creative work. Their accounts also described different preferences for participating in editing. These envisioned applications and their anticipated benefits were not evaluated in this study.

\subsection{Adapting Available Scents to Personal Preferences and Memories}

P24 wanted to fine-tune a perfume they largely liked but preferred slightly more bitter, explaining, \textit{``If it could take my perfume and make it a little more bitter, it would be perfect for me.''} P21 similarly envisaged adjusting a purchased home fragrance that felt pungent or uncomfortable when lit. P36 wanted a purchased perfume to approach a personally remembered stage of fruit ripeness. The appeal was being able to adjust a particular feature of an available product, with P24 specifically hoping to avoid searching again for a nearly identical replacement.

Captured scents could also be adjusted toward personal references. P28 imagined using osmanthus they could capture as a scent base and editing it toward the osmanthus scent remembered from their hometown. They also welcomed personally participating in capture and editing. P42 wanted to recreate the atmosphere of arriving home from primary school while their mother cooked and the rice was nearly ready, without specifying a scent base. Other uses began with a pleasing encounter. P31 imagined capturing a scent during a forest visit or hike, adjusting it, and using it in a study or bedroom. P05 would collect wet soil in a jar and consider editing only if its scent no longer matched the comforting impression of soil after rain. Editing could therefore help approach a remembered experience, adapt an encountered scent for later use, or restore an impression that seemed to have changed.

\subsection{Adapting Scent Use Across Times, Places, and People}

Some participants wanted continued variation. P07 imagined preparing a scent to wear according to that day's preferences. P44 proposed seasonal room fragrances, moving from floral-fruity or aquatic impressions in warmer seasons to coffee, woody, or milky qualities in colder weather. P26 wanted one laundry detergent to support different fragrances, hoping to avoid buying a separate product for each scent, although they did not specify how these would be incorporated. P39 sought reliable access to a preferred state. Finding a perfume's initial application too strong, they imagined capturing its preferred later phase, preserving or slightly adjusting it, and using it when going out, explaining, \textit{``Next time I use it, I would use only the dry-down.''} Personalization could therefore involve continued variation or returning to a preferred impression.

Where a scent would be used and who else would encounter it also mattered. P46 wanted different scents for rest, reading, and work in different rooms. P29 already restricted fragrance use to a private office because others at home disliked it, and welcomed the interviewer's suggestion of a portable option with a limited personal range. These accounts connect suitability with the activity, the scent's spatial reach, and other people's preferences.

\subsection{Choosing When to Create, Delegate, or Reuse}

In a perfumery context, P12 proposed preparing an initial formulation, specifying what to strengthen, and asking the system to develop variations, explaining, \textit{``It could make one sample, or even ten samples. Then I would iterate on those samples individually.''} They also wanted liquid dispensing to connect this workflow with physical sample preparation. Other participants imagined scent within broader creative activities. P37 wanted to make scents as a hobby, drawing on characters, books, or places and sharing the stories behind them. P40 wanted scents corresponding to photography scripts, lighting, and atmosphere to help a model enter the intended scene. These latter accounts left the starting base and particular editing process unspecified.

Participation could also vary with the activity. Imagining hotel operation, P22 wanted ready-to-use presets, explaining, \textit{``I am just a hotel operator... this is not the main purpose of my job.''} In education, the same participant wanted learners to connect descriptive terms with smelled examples and guide the system through judgments and requests. These contrasting expectations distinguish developing alternatives, learning through editing, and using prepared results. Each activity gives users a different reason to intervene and a different amount of editing work they wish to undertake.

\section{Discussion}

\subsection{Olfactory Editing as Selective Transformation}

ScentRemix implements scent editing through an additive approach in which a pre-existing scent base continues to be delivered alongside adjustable modifiers. This is a design choice rather than an inherent requirement of scent editing. Keeping the base physically present provides a concrete starting point for relative requests and comparisons: users can encounter a particular scent, identify qualities to develop or change, and evaluate successive versions without accessing or reconstructing its underlying formulation. However, a fixed base stream also constrains what can be changed. The system cannot directly remove constituents of the base or independently reduce its delivery. Adding modifiers may alter the overall percept through mixture interactions, including masking, but the physical presence of the base does not guarantee that its original qualities remain perceptually recognizable, or that the qualities retained are those users wish to preserve. The independently controlled modifier channels also allow successive configurations to be tried without preparing a new formulation of the original scent base.

We propose \emph{version relationship} as an analytical lens for examining how users understand an edited scent as a revision of a particular base. P01 emphasized inherited and added qualities, while P03 described a new scent arising from the original. Both linked the result to its base but emphasized different aspects of the transformation. P22 recognized a correction while remaining dissatisfied with an unwanted quality that persisted. Conversely, P45 perceived that an initially prominent ripe-fruit quality had disappeared, despite the continued physical presence of the base. These accounts distinguish physical continuity, perceived continuity, and the desirability of retained characteristics. Similarly, 16 of 90 sessions showed relatively high goal alignment (5--7) but lower source-feature retention (1--4; Figure~\ref{fig:quantitative-results}A), although these ratings alone cannot establish which qualities were retained or valued. Interfaces could therefore pair desired changes with optional preservation goals and support comparison across versions, helping users distinguish continuity they value from characteristics they still wish to remove. We treat \emph{version relationship} as a conceptual lens, and the present study does not establish when users would reject such a relationship altogether.

Provenance also matters to users' relationships with existing scents. Our captured fruit scents were researcher-prepared, while personally selecting and collecting a source could introduce a different connection to the material. Purchased perfumes can likewise carry memories or preferences. Future systems should consider why a scent base was chosen and what the user wishes to carry forward, as well as how it was obtained. This extends prior HCI work on collecting and replaying everyday odors \cite{lu2020exploring} by considering how source-linked scents may subsequently be transformed while preserving characteristics that matter to users.

These considerations clarify what starting from an existing scent adds beyond systems such as AromaGen. AromaGen supports natural-language refinement after generating an initial scent from semantic input \cite{wen2026aromagen}. ScentRemix instead begins with a scent that exists independently of the current AI process and retains it as physical material throughout editing. This makes the encountered characteristics of a particular starting scent, and users' judgments about changing or retaining them, central to the task from the outset. However, the usefulness of an existing reference remains task-dependent. A base close to the target may help users express remaining differences, while persistent unwanted qualities may limit progress. P36 also perceived little difference between editing a base and starting from a material library. A generated scent can likewise become an editing reference once users have smelled it and identified what to change next. Our study therefore does not establish an efficiency advantage over generation from scratch, nor does it claim iteration itself as novel. Rather, it examines how a persistent, pre-existing scent shapes editing intentions and evaluations, while revealing both the possibilities and constraints of an additive implementation.

\subsection{Supporting Revision, Understanding, and Reuse}

The AI's interpretation of a request may differ from the user's perception of the resulting mixture, leaving an apparently suitable adjustment only partly successful.
We chose natural language to let users express intended changes in their own terms, including abstract and cross-sensory impressions, without first translating them into 6 predefined modifier controls. This also allowed us to examine how editing intentions were articulated and revised through language, while keeping user input independent of the specific modifier vocabulary. Direct controls such as sliders could offer more explicit parameter-level adjustment and may complement language input; our study did not compare these approaches. Smelling and revision let users respond to a concrete result without specifying a complete formulation or exact amount of change in advance. Mean ratings rose across continuing sessions (Figure~\ref{fig:quantitative-results}B), and interviews showed how users clarified requests, responded to new problems, or asked to move back after an adjustment went too far. These observations support iterative refinement without establishing that the AI learned individual sensory meanings. Making previous versions easy to compare and revisit could help users identify improvements and recover desirable qualities from earlier attempts.

Positive system-experience ratings (Figure~\ref{fig:quantitative-results}D) suggest that users could feel able to guide an edit, yet the interviews also reveal attribution uncertainty when results fell short. P22 questioned whether they had named an unwanted quality accurately, while P08 considered both concentration change and adaptation. Related HCI work has similarly used differences between human and AI interpretations of olfactory experience as a resource for reflection \cite{chen2026smell}. These accounts motivate considering \textbf{cascading misattribution} as a possible design risk. A request could be interpreted appropriately but only partly realized, or its effects could be difficult to perceive, leading users to question their wording or the AI's understanding. The study does not establish that such misattribution occurred. Systems could distinguish how a request was interpreted from which changes they can attempt, while version comparison could support perceptual judgment. Such feedback may help users decide whether to clarify a request, reduce an adjustment, try another direction, or accept a limit, without assuming that repeated rephrasing will resolve every mismatch.

Editing should also lead into use. Participants envisaged developing alternatives, occasionally readjusting a scent, and reusing an established result. Systems could preserve versions with their associated requests and descriptions, support recall without repeating the dialogue, and allow renewed editing as preferences change. The same person may want close involvement in creative work and a prepared result in routine use. Evaluation should therefore examine whether users can obtain and reuse suitable scents with an appropriate amount of effort, alongside their ability to modify them.

\subsection{Scope, Limitations, and Future Research}

The findings reflect three fruit scents, a limited modifier set, and laboratory tasks supported by source information, the inspiration list, and task guidance. The scent-base conditions differed in materials, source introductions, and initial perceptual ratings. Their comparison therefore describes editing under these conditions as presented, without isolating material provenance or establishing a general advantage of captured scents or commercial fragrances. Session length was not randomly assigned, so later-round improvements do not establish the causal benefit of additional rounds. Participants' future-use visions also require evaluation of their feasibility and practical value.

The prototype lacked independent control of scent-base concentration, restricting requests that separated overall intensity from scent character. Commanded channel weights, actual airflow ratios, and gas-phase composition are distinct quantities. Pinch-valve response can be nonlinear, and outlet concentration was not measured at every setting. The present data therefore cannot attribute particular mismatches to a verified physical cause. Future work should calibrate airflow and delivered output and independently control base intensity and modifier adjustment. This would support investigation of making a scent lighter while retaining its character, or strengthening one quality without intensifying the whole mixture.

Broader studies should examine which requests remain useful across floral, woody, food-related, and environmental scents, and which depend on specific materials or bases. Comparing generation from scratch with editing bases close to or far from a target could clarify how starting references affect expression, exploration, and evaluation. Longer-term studies should let users choose scents for their own purposes and track why they modify, reuse, or abandon versions. Assessing goal fulfillment, desired feature retention, personal liking, and actual use separately would help establish when an edit becomes a scent people want to keep and where editing offers lasting value.

\section{Conclusion}

We presented ScentRemix, an AI-assisted system for language-guided, iterative scent editing that keeps an existing scent as a perceptual reference while introducing adjustable scent materials. A mixed-methods study with 45 participants showed how scent bases shaped editing intentions and how users refined requests after smelling successive versions. Participants evaluated outcomes through goal fulfillment, the desirability of retained features, and personal preferences. These findings position scent editing as complementary to scent generation, with interaction organized around modifying, comparing, and interpreting versions of an existing scent. We propose version relationship as a lens for distinguishing how users understand an edited scent as a revision of its base from whether the retained characteristics are actually desired. ScentRemix provides a basis for investigating source-linked editing across broader odor domains and for designing interfaces that support modification and reuse in everyday and creative activities.

\begin{acks}
This work was supported by the Science and Technology Project of China Grain Reserves Group (Sinograin) under Grant No.~ZCL2025-14.
\end{acks}

\bibliographystyle{ACM-Reference-Format}
\bibliography{sample-base}

\appendix

\begin{table*}[p]
    \section*{Appendix}
    \centering
    \caption{\textbf{Expert-informed synthesis of candidate scent directions.}
    Decisions reflect convergence, disagreement, overlap, and implementation risk rather than vote counts. Rows summarize consultation candidates, not a one-to-one mapping of the broader transformation categories in Section~\ref{sec:modifier_development}.}
    \label{tab:modifier_synthesis_appendix}
    \Description{Expert synthesis and design decisions for ten candidate scent directions. Green/unripe and peel/zesty were retained. Juicy/pulpy was retained with a caveat about transferability across fruits. Sweet was narrowed to fruity-sweet because sweetness can refer to different material families. Waxy, creamy, and lactonic qualities were merged as waxy/lactonic. Ripe, overripe, and fermented qualities were consolidated as fermented/overripe, while rotten was deferred because of material and safety concerns. Citric/sour was deferred because of uncertainty about olfactory versus taste or trigeminal sensations; floral because of expert disagreement; and tropical and sparkling because of limited support or applicability to the selected fruits. Decisions reflect qualitative synthesis rather than expert vote counts.}
    \footnotesize
    \renewcommand{\arraystretch}{1.08}
    \begin{tabular}{@{}p{0.19\textwidth}p{\dimexpr0.56\textwidth-4\tabcolsep\relax}p{0.25\textwidth}@{}}
        \toprule
        \textbf{Candidate direction} & \textbf{Expert synthesis} & \textbf{Design decision} \\
        \midrule
        Green / unripe / fresh &
        Several experts considered green or unripe notes meaningful and relatively implementable. Fresh was more subjective. &
        Retained as Green / unripe \\
        Juicy / pulpy &
        Sensory-design, natural-aroma, and food-sensory perspectives supported flesh or juiciness. E7 cautioned against assuming a shared molecular basis across fruits. &
        Retained with a transferability caveat \\
        Sweet &
        Considered comprehensible, but E5--E7 noted cultural and material-family ambiguity, including fruity versus vanilla, caramel, or dessert sweetness. &
        Narrowed to Fruity-sweet \\
        Peel / zesty &
        Multiple experts identified peel, citrus-oil, or skin notes as comparatively clear and materializable, especially for citrus or apple-like cases. &
        Retained as Peel / zesty \\
        Waxy / creamy / lactonic &
        Perfumery feedback linked these qualities. Food-sensory feedback suggested waxy or heavy qualities may be less salient to consumers. &
        Merged as Waxy / lactonic \\
        Ripe / overripe / fermented / rotten &
        Treated as related continua, with rotten notes raising material and safety concerns. &
        Retained as Fermented / overripe, with rotten deferred \\
        Citric / sour &
        E5 emphasized consumer salience. E6 cautioned that sourness may involve taste or trigeminal sensation rather than pure olfaction. &
        Deferred as a future extension \\
        Floral &
        E5 and E7 supported fruity--floral overlap. E6 questioned whether shared molecules justified a broad floral modifier for fruit editing. &
        Deferred due to disagreement \\
        Tropical &
        Suggested as a sulfur-containing fruit-family direction, mainly by 1 expert, and less central to the present fruit set. &
        Deferred \\
        Sparkling &
        Suggested as a citrus-like soda or sparkling quality, mainly by 1 expert, with limited support as a reusable direction across fruits. &
        Deferred \\
        \bottomrule
    \end{tabular}
\end{table*}

\begin{table*}[p]
    \centering
    \caption{\textbf{Inspiration list for fruit scent editing.}
    These 27 descriptors and definitions were an optional aid to imagining and expressing changes. Participants could use their own language. The terms are distinct from the system's 6 operational modifiers.}
    \label{tab:fruit-scent-descriptors}
    \Description{Optional inspiration list pairing 27 descriptors with explanations for imagining and expressing fruit-scent changes. Leafy evokes tender leaves and stems; astringent, drying or puckering; fresh, newly picked or cut fruit; sparkling, a carbonation-like impression; crisp, firm fruit with a sharp, clean character; sour, tangy fruit acidity; green, leaves, stems, or unripe fruit; fruity, sweet fruit flesh; tropical, tropical-fruit associations; sweet, ripe-fruit, lactonic, or gourmand-like sweetness; sour and sweet, balanced tanginess and sweetness; juicy, moisture and succulence; watery, transparent aromas such as watermelon or cucumber; clean, a clear single-fruit impression; fleshy, dense and full-bodied fruit flesh; bitter, citrus pith; peely, citrus rind and oils; waxy, the texture of fruit skin; spicy, warm pungency; velvety, smooth and rounded qualities; creamy, rich and soft lactonic qualities; soft, low harshness; soothing, comforting and non-pungent fruitiness; artificial, synthetic candy-like fragrance; fermented, fruit-wine or yeasty notes; overly sweet, dense or cloying sweetness; and rotten, spoilage or extreme overripeness. Participants could use their own language, and this list was distinct from the system's six operational modifiers.}
    \footnotesize
    \renewcommand{\arraystretch}{1.15}
    \begin{tabular}{@{}p{0.17\textwidth}p{\dimexpr0.83\textwidth-2\tabcolsep\relax}@{}}
        \toprule
        \textbf{Descriptor} & \textbf{Meaning \& Characteristics} \\
        \midrule
        1. Leafy & A green, leafy aroma reminiscent of tender leaves and fruit stems. \\
        2. Astringent & A drying, puckering sensation reminiscent of unripe persimmon, citrus peel, or pineapple. \\
        3. Fresh & Natural, clear, and lively, like fruit that has just been picked or freshly cut. \\
        4. Sparkling & Bright and lively, with a crisp sensation reminiscent of carbonation bursting in the nose. \\
        5. Crisp & A sharp, clean cross-modal impression like biting into a firm fruit such as a green apple. \\
        6. Sour & A sharp, mouth-watering fruit-acid impression that feels stimulating and tangy. \\
        7. Green & A raw, green impression reminiscent of plant leaves, stems, or unripe fruit. \\
        8. Fruity & A general fruit-like aroma with a sweet, fleshy character. \\
        9. Tropical & A vivid, warm, and exotic character associated with tropical fruits. \\
        10. Sweet & A rich, full sweet impression associated with ripe fruit flesh, lactonic notes, or gourmand-like aromas. \\
        11. Sour and Sweet & A bright, approachable fruit impression with a balanced interplay of sourness and sweetness. \\
        12. Juicy & A juice-filled, thirst-quenching impression that evokes abundant moisture and succulence. \\
        13. Watery & A transparent, watery aroma reminiscent of high-moisture produce such as watermelon or cucumber. \\
        14. Clean & A simple, direct, and clear single-fruit impression. \\
        15. Fleshy & A dense, soft fruit-flesh impression with a rich, full-bodied aroma. \\
        16. Bitter & An aromatic bitter undertone reminiscent of the white pith beneath citrus peel. \\
        17. Peely & A peel-like character reminiscent of orange or pomelo rind and citrus essential oils. \\
        18. Waxy & A slightly astringent, matte, waxy texture reminiscent of the surface of fruit skin. \\
        19. Spicy & A warm, spice-like pungency. \\
        20. Velvety & Smooth and rounded, without sharp edges, often associated with a refined lactonic texture. \\
        21. Creamy & Rich, soft, and creamy, often evoking the lactonic character of peach, apricot, fig, or banana. \\
        22. Soft & Low in harshness, rounded, and non-aggressive. \\
        23. Soothing & Soft and non-pungent, with a warm fruity character that feels emotionally comforting. \\
        24. Artificial & A deliberately constructed, synthetic-fragrance character reminiscent of old-fashioned candy. \\
        25. Fermented & A ripe-fruit, fruit-wine, or yeasty aroma with a slightly boozy character. \\
        26. Overly Sweet & An excessively sweet, dense, or slightly cloying impression. \\
        27. Rotten & A sharp off-odor associated with spoilage, extreme overripeness, or oxidized fats. \\
        \bottomrule
    \end{tabular}
\end{table*}

\end{document}